\documentclass[lettersize,journal]{IEEEtran}

\usepackage{amsmath,amsfonts}
\usepackage{array}
\usepackage{subfig}
\usepackage{cite}
\usepackage{textcomp}
\usepackage{stfloats}
\usepackage{verbatim}
\usepackage{multicol}
\usepackage{multirow}
\usepackage{booktabs}
\usepackage{graphicx}
\usepackage{bm}
\usepackage{color}
\usepackage{pifont}
\usepackage{xcolor}
\definecolor{steel}{HTML}{1D70B8}
\def\BibTeX{{\rm B\kern-.05em{\sc i\kern-.025em b}\kern-.08em
    T\kern-.1667em\lower.7ex\hbox{E}\kern-.125emX}}
\usepackage{balance}
\usepackage{amsthm}

\newcommand{\realbl}[1]{{\textcolor{steel}{#1}}}
\newcommand{\re}[1]{{\textcolor{red}{#1}}}
\newcommand{\cmark}{\ding{51}}
\newcommand{\xmark}{\ding{55}}
\makeatletter
\newif\if@restonecol
\makeatother

\usepackage[linesnumbered,ruled,vlined]{algorithm2e}
\SetKwComment{Comment}{$\triangleright$\ }{}
\SetKwRepeat{Do}{do}{while}
\SetKwInOut{Input}{Input}
\SetKwInOut{Output}{Output}

\renewcommand{\paragraph}[1]{\smallskip\noindent\textbf{#1.}}
\newcommand{\subparagraph}[1]{\smallskip\noindent\textbf{\underline{#1.}}}

\usepackage[colorlinks=true,linkcolor=black,citecolor=black,urlcolor=black]{hyperref}
\usepackage[preserveurlmacro]{breakurl}

\begin{document}

\title{Heterogeneous Joint Detection for Uplink NOMA with Coexisting Semantic and Bit Users}

\author{
Mingkai Xu, Yongpeng Wu, \IEEEmembership{Senior Member,~IEEE},\thanks{M. Xu, Y. Wu (\emph{corresponding author}) and W. Zhang are with the
School of Integrated Circuits (School of Information Science and Electronic Engineering), Shanghai Jiao Tong University, Shanghai 200240, China (e-mail: {michaelxu, yongpeng.wu, zhangwenjun}@sjtu.edu.cn).} Yuxuan Shi,\thanks{Y. Shi is with the Department of Broadband Communication, Pengcheng Laboratory, Shenzhen 518000, China (e-mail: shiyx01@pcl.ac.cn).} Yihao Ang\thanks{Y. Ang is with the School of Computing, National University of Singapore, Singapore 119077 (e-mail: yihao\_ang@comp.nus.edu.sg).}, Wenjun Zhang, \IEEEmembership{Fellow,~IEEE}, \\Ping Zhang, \IEEEmembership{Fellow,~IEEE}\thanks{P. Zhang is with the State Key Laboratory of Networking and Switching Technology, Beijing University of Posts and Telecommunications, Beijing 100876, China (e-mail: pzhang@bupt.edu.cn).}
}


\maketitle

\begin{abstract}
As semantic communications emerge as a native-AI paradigm for 6G, the coexistence of semantic users (SUs) and bit users (BUs) is envisioned as a critical transitional phase. However, existing non-orthogonal multiple access (NOMA) schemes primarily rely on successive interference cancellation (SIC), which suffers from high latency and error propagation problems, particularly when disentangling continuous semantic features from discrete digital symbols. To address these limitations, we propose heterogeneous joint NOMA (HJ-NOMA), an uplink framework designed to accommodate the coexistence of a BU and an SU under both additive white Gaussian noise and fading channels. HJ-NOMA is realized through a deep learning-based parallel detection network that enables the reliable semantic recovery and accurate symbol detection without resorting to SIC. Specifically, a dual-stream pre-processor first extracts the modality-specific features, followed by a vision transformer (ViT)-based backbone for collaborative interference mitigation. To enable reliable symbol-wise demodulation for the BU, a heterogeneous symbol alignment module (HSAM) restores the temporal structure of symbols by projecting compressed symbol features back into the temporal domain. The detection network is further driven by a physical consistency objective that incorporates the SIC constraint in a differentiable manner, thereby coupling the optimization of two users. Simulation results demonstrate that HJ-NOMA significantly outperforms various homogeneous and heterogeneous multi-user schemes across different channel and bandwidth scenarios, effectively breaking the robustness and generalization bottlenecks of heterogeneous NOMA.
\end{abstract}


\section{Introduction}
\IEEEPARstart{E}{nvisioned} to go beyond enhanced data rate and connectivity, the sixth-generation (6G) wireless communication systems are expected to support ubiquitous intelligence through artificial intelligence (AI)-native networks. This naturally calls for a deep integration of AI into network architectures. In this context, semantic communication (SemCom) emerges as a pivotal paradigm shift from content-agnostic bit transmission to content-aware semantic delivery~\cite{weaver1953recent}, which can fundamentally improve the transmission efficiency and task understanding capability. Driven by deep learning (DL) techniques and joint source-channel coding (JSCC) schemes~\cite{djscc}, most existing SemCom works have demonstrated efficient, robust transmission performance under various bandwidth and channel conditions~\cite{ntscc,10015684,9438648,10891405,10559783}.

With the surge in connection density and the increasing diversity of interconnected devices, the transition from point-to-point to multi-user scenarios is becoming increasingly crucial for practical communication systems. In an early study, Xie et al.~\cite{9830752} investigated multi-user SemCom for different intelligent tasks, demonstrating improved performance compared to conventional coding methods. Subsequently, more research began to explore new multiple access (MA) techniques for SemCom. MDMA~\cite{zhang2023model} leverages the semantic-domain resource to extract the shared and personalized semantic information from different users, which facilitates user differentiation. DeepMA~\cite{10288558} learns the orthogonality of semantic vectors during model training, thereby recovering the data of each device from the superposed signal. More recently, a token-domain MA framework~\cite{qiao2025todma} has been proposed, which considers the token as the universal semantic unit to accommodate the efficient processing of large language models.

Among various MA schemes, non-orthogonal MA (NOMA)~\cite{6692652,7263349} has garnered widespread research interest. By multiplexing distinct users on shared frequency resources, NOMA achieves superior spectrum efficiency and massive connectivity at the cost of introducing controllable interference among users. Hence, a multi-user detection (MUD) algorithm is required at the receiver to cancel the interference. Generally, NOMA techniques can be categorized into \emph{code-domain} NOMA (e.g., SCMA~\cite{6666156}) and \emph{power-domain} NOMA~\cite{7676258}. This paper focuses on the latter, which typically exploits the power disparity for superposition coding. In conventional power-domain NOMA, successive interference cancellation (SIC) is a widely used MUD mechanism for separating the superposed signals.

DL-driven conventional NOMA receivers have been actively studied. Data-driven and end-to-end frameworks have been developed to learn channel characteristics and perform joint detection of multi-user signals, exhibiting superior robustness under various channel models~\cite{8387468,9424611,8952876}. Meanwhile, model-driven SIC detectors are enhanced with unfolded neural networks and transfer learning to improve the accuracy and adaptability under changing environments~\cite{9242305,10122171}. DL has also been used to jointly address NOMA signal detection and power allocation in cognitive radio networks~\cite{9839322}. These works, however, only consider homogeneous bit users transmitting discrete modulation symbols. They cannot be directly applied to semantic multiple access or heterogeneous semantic-bit scenarios.

Furthermore, there have been many studies on semantic-aware NOMA discussing the cooperation of semantic users (SUs). For the downlink scenario, an end-to-end NOMA framework is proposed in~\cite{10225385}, including an asymmetric quantizer and a learnable modem for semantic unequal protection. A semantic fusion module is further designed in~\cite{10437864} to dynamically integrate the semantic features of different users according to channel states. For the uplink scenario, a distributed JSCC image transmission framework is introduced in~\cite{10279499}, where the receiver employs a single decoder to jointly recover the images of two SUs. Other works extend SIC algorithms to the semantic domain by considering the correlations between SUs, achieving a robust cooperative decoding ability~\cite{10848221,10938856}.

Despite substantial progress in semantic-aware multi-user communications, limitations remain in certain aspects.

\begin{itemize}
\item \textbf{Homogeneity Assumption.} Most existing works assume an all-SU homogeneous system. However, the standardization of SemCom still faces several critical challenges~\cite{11435025}, and future networks are characterized by the coexistence of humans, machines, and other different devices~\cite{9953095}. While semantic approaches excel in cognitive reasoning and task execution, classic separation source-channel coding (SSCC) approaches are superior in ensuring bit-level transmission accuracy. Such service diversity drives a heterogeneous framework to accommodate semantic-aware devices and legacy devices. Hence, homogeneous schemes cannot fulfill the diverse requirements of practical heterogeneous systems.

\item \textbf{Performance Saturation.} SemCom effectively mitigates the "cliff effect" under noisy channels, but tends to reach a performance plateau at a high signal-to-noise ratio (SNR). In favorable channel conditions, bit-based communication (BitCom) with VVC image coding~\cite{vvc} is observed to surpass DL-based semantic methods in pixel-level fidelity~\cite{10960324}. Moreover, the learned semantic JSCC suffers from distribution shift compared to conventional SSCC, restricting its generalization performance~\cite{11002422}. Hence, homogeneous semantic MA fails to exploit the full transmission potential of BitCom.

\item \textbf{SIC Bottleneck.} SIC-based modules are extensively adopted in semantic NOMA~\cite{10437864,10848221,10938856}, yet remain fragile and inefficient. Specifically, early-stage decoding failures will cause cascading errors in subsequent users, leading to error propagation across users~\cite{5910122}. Therefore, SIC is sensitive to power allocation strategies and signal-to-interference-plus-noise ratio (SINR) fluctuations. Meanwhile, its serial nature indicates a significant latency during signal detection, which may hinder its application in practical systems.
\end{itemize}

In response to these limitations, a few works have started to investigate the heterogeneous fashion, where SUs and bit users (BUs) coexist in the multi-user system. From a theoretical perspective,~\cite{9953095} characterizes the achievable rate regions and power regions of heterogeneous NOMA, demonstrating its advantages over conventional NOMA and OMA. Other relevant studies focus on resource allocation optimization involving power control, bandwidth allocation, and user scheduling~\cite{10158994,10530540}. However, these works generally assume ideal SIC without error propagation and lack a specific transceiver design. To fill this gap,~\cite{10462922} proposes an implementation of heterogeneous downlink NOMA for image communication, where the semantic-bit symbol pairs are rearranged at the base station (BS) to mitigate the interference, and SIC is applied at user terminals. Nevertheless, challenges arise when considering the uplink scenario. Unlike in the downlink, uplink users cannot directly exchange information to pre-cancel the interference prior to transmission, which shifts the burden of heterogeneous signal detection to the BS receiver.

To address the aforementioned issues, we dive deep into heterogeneous uplink NOMA for image transmission. Specifically, the SU transmits continuous semantic features extracted by neural networks, while the BU transmits discrete modulation symbols via digital schemes. To overcome the multi-user interference imposed by the fundamental discrepancy between the two signal modalities, a joint detection network is proposed to perform parallel interference cancellation, which inherently prevents the notorious error propagation problem of SIC. This network is designed to perform modality-specific processing, collaborative interference mitigation, and task refinement. By formulating a multi-task objective, the detector learns how to regress the semantic representation of the SU and simultaneously estimate the symbol probability of the BU. The contributions of this paper are summarized as follows:

\begin{itemize} 
    \item We propose heterogeneous joint NOMA (HJ-NOMA)\footnote{The reproducible code will be available at \burl{https://github.com/MacroMicroMichael/HJ-NOMA-Semantic-Communication}.}, the first uplink NOMA framework with a concrete transceiver design to accommodate the coexistence of an SU and a BU. Its joint detection mechanism is motivated by the fundamental modality difference between semantic features and modulation symbols.

    \item We develop a parallel detection network to jointly recover the signals of both users via modality-aligned feature extraction and collaborative interference cancellation without employing SIC. To enhance the demodulation performance of the BU, a heterogeneous symbol alignment module (HSAM) is proposed to restore the temporal structure of digital symbols.

    \item We formulate a multi-task learning objective that enforces physical superposition consistency via a novel inter-user loss, which couples the optimization of the BU and the SU and guides the joint detection process. Furthermore, an end-to-end fine-tuning stage is employed for offline adaptation of the encoded semantic features, ensuring that they better match the distribution of BU symbols prior to transmission.
\end{itemize}

Extensive image transmission experiments demonstrate that the proposed HJ-NOMA surpasses homogeneous and heterogeneous baselines across most SNR and bandwidth regimes, while offering superior robustness and generalization ability.

\begin{figure*}[tbp]
	\centering
	\includegraphics[width=0.95\textwidth]{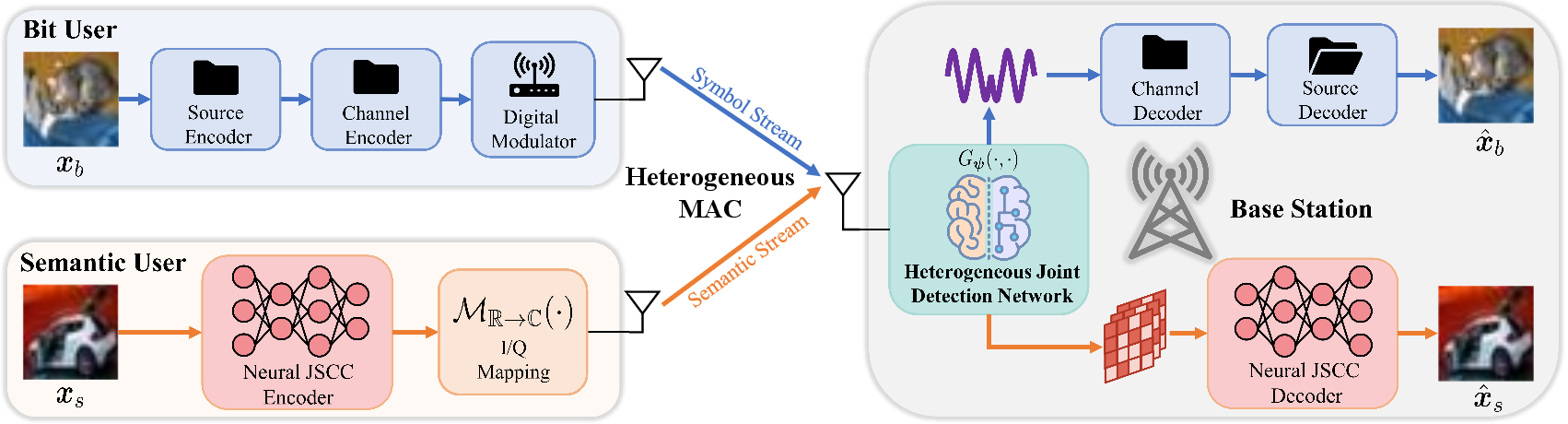}
	\caption{Framework of our proposed HJ-NOMA, where a novel joint detector performs heterogeneous interference cancellation.}
	\label{fig:framework}
\end{figure*} 

\section{System Model and Proposed Framework}
\subsection{Problem Formulation}

Consider a single-antenna two-user uplink NOMA system, where a base station (BS) coordinates the synchronous transmission from one bit user (BU) and another semantic user (SU). Let $\bm{y}_b\in \mathcal{S}^{k}$ and $\bm{y}_s\in \mathbb{C}^k$ denote the transmitted signals of the BU and SU, respectively. Each symbol of $\bm{y}_b$ is a complex value taken from a finite constellation set $\mathcal{S}$, which is defined by its digital modulation scheme. On the other hand, the complex signal $\bm{y}_s$ is usually derived from a real-value semantic vector $\bm{w}_s\in\mathbb{R}^{2k}$. This is achieved by mapping the first half of $\bm{w}_s$ to the real part and the second half to the imaginary part. We define an operator $\mathcal{M}_{\mathbb{R}\to\mathbb{C}}(\cdot)$ to describe this conversion, so that $\bm{y}_s=\mathcal{M}_{\mathbb{R}\to\mathbb{C}}(\bm{w}_s)$, where 
\[
y_{s,i}=w_{s,i}+j w_{s,i+k}, \quad i=1,2,\cdots,k.
\]

Before transmission, power normalization is performed to enforce an average power constraint. Then, the signals of two users are transmitted over the wireless multiple access channel (MAC) via superposition coding, which arrives at the BS as
\begin{equation}
	\bm{z} = \sqrt{P_{1}}\boldsymbol{h}_1\odot\boldsymbol{y}_{s} + \sqrt{P_{2}}\boldsymbol{h}_2\odot\boldsymbol{y}_{b} + \boldsymbol{n},\label{eq:mac}
\end{equation}
where $\odot$ denotes the element-wise multiplication, $P_{1}$ and $P_{2}$ are the transmission powers allocated to the SU and the BU, respectively. $\boldsymbol{h}_1, \boldsymbol{h}_2\in \mathbb{C}^k$ are the channel state information (CSI) from two users to the BS and $\boldsymbol{n}\sim \mathcal{CN}(0, \sigma_n^2\mathbf{I}_k)$ is the additive white Gaussian noise (AWGN) with average power $\sigma_n^2$. The two users satisfy the individual power constraints $0\le P_1\le P_{\text{max}}, 0\le P_2\le P_{\text{max}}$, where $P_{\text{max}}$ denotes the maximum transmission power of each user.

In this paper, unless otherwise specified, we assume that the BS obtains perfect CSI. Denote $\bm{h}=[\boldsymbol{h}_1,\boldsymbol{h}_2]^T\in\mathbb{C}^{2\times k}
$. Thereafter, the BS attempts to detect the semantic representation $\boldsymbol{w}_s$ of the SU and the modulation signal $\boldsymbol{y}_b$ of the BU from the observation $\boldsymbol{z}$. From the perspective of maximum a posteriori (MAP), this problem can be formulated as
\begin{align}
	\boldsymbol{\hat{y}}_b&=\underset{\boldsymbol{y}_b\in\mathcal{S}^k}{\arg\max}~\log P(\bm{y}_b|\bm{z}, \bm{h}),\label{eq:bu_map}\\
	\boldsymbol{\hat{w}}_s&=\underset{\boldsymbol{w}_s\in\mathbb{R}^{2k}}{\arg\max}~\log p(\bm{w}_s|\bm{z}_r, \bm{h}),\label{eq:su_map}
\end{align}
where $\bm{z}_r$ denotes the real-value channel output converted from $\bm{z}$ by reversing $\mathcal{M}_{\mathbb{R}\to\mathbb{C}}(\cdot)$. Similarly, we define $\mathcal{M}_{\mathbb{C}\to\mathbb{R}}(\cdot)$ as
\[\bm{z}_r = \mathcal{M}_{\mathbb{C} \to \mathbb{R}}(\bm{z}) = \left[ \Re(\bm{z})^T, \; \Im(\bm{z})^T \right]^T,\]
where $\Re(\cdot)$ and $\Im(\cdot)$ denote the real and imaginary parts, respectively. Notice that solving \eqref{eq:bu_map} yields $k$ discrete constellation points from $\mathcal{S}$, which is equivalent to classifying each element of $\boldsymbol{y}_b$ into one of the possible symbols in $\mathcal{S}$. Therefore, we model the task of BU detection as a classification problem~\cite{8454325}, where a parameterized neural network classifier $\hat{P}(\boldsymbol{y}_b|\bm{z}, \bm{h})$ estimates the true discrete posterior $P(\boldsymbol{y}_b|\bm{z}, \bm{h})$ by minimizing a cross-entropy loss:
\begin{align}
\mathcal{L}_{\text{bit}}&={\min}~\mathbb{E}_{\boldsymbol{y}_b,\bm{z}, \bm{h}}\left[-\log \hat{P}(\bm{y}_b|\bm{z}, \bm{h})\right].\label{eq:bu_objective}
\end{align}
Meanwhile, \eqref{eq:su_map} seeks the maximization of the continuous posterior $p(\boldsymbol{w}_s|\boldsymbol{z}_r,\bm{h})$ by searching over the continuous semantic space. Estimating $\boldsymbol{w}_s$ from the observation $\boldsymbol{z}_r$ is naturally a regression task, which drives us to model the task of SU detection as a regression problem. For SU, the observation $\boldsymbol{z}_r$ contains $\boldsymbol{y}_b$, a complicated interference which renders $p(\boldsymbol{w}_s|\boldsymbol{z}_r, \bm{h})$ intractable. Instead, we approximate the true posterior with a multivariate Gaussian distribution
\[ \hat{p}(\boldsymbol{w}_s|\boldsymbol{z}_r, \bm{h})=\mathcal{N}(\boldsymbol{w}_s;G(\boldsymbol{z}_r, \bm{h}),\sigma^2\mathbf{I}_{2k}),
\]
where the mean is estimated via a learnable network $G(\cdot,\cdot)$. Under this Gaussian approximation, the MAP objective of SU can be expressed as minimizing a squared difference:
\begin{align}
\mathcal{L}_{\text{sem}}&={\min}~\mathbb{E}_{\bm{w}_s,\bm{z}_r, \bm{h}}\left[-\log \hat{p}(\bm{w}_s|\bm{z}_r, \bm{h})\right]\notag\\
	&\propto {\min}~\mathbb{E}_{\bm{w}_s,\bm{z}_r, \bm{h}}\Vert \bm{w}_s-G(\boldsymbol{z}_r, \bm{h})\Vert_2^2.\label{eq:su_objective}
\end{align}
Hence, the detection problems of the BU and the SU are formulated into classification and regression objectives, respectively. This differentiated modeling strategy effectively exploits the fundamental heterogeneity of the SU and the BU, laying a foundation for optimizing the subsequent detector design.

\subsection{Proposed Framework}
The proposed HJ-NOMA works in the scenario of image transmission, which is illustrated in Fig.~\ref{fig:framework}. Denote the source images at BU and SU as $\boldsymbol{x}_b, \boldsymbol{x}_s \in \mathbb{R}^{n}$, respectively.
\subsubsection{Transmitter}

The BU employs a standard SSCC scheme. Specifically, the image is successively processed by a conventional image encoder (e.g., BPG~\cite{bpg}, VVC~\cite{vvc}), a channel encoder (e.g., LDPC~\cite{ldpc}), and an $M$-QAM modulator to generate the transmitted signal $\bm{y}_{b}\in \mathcal{S}^{k}$, where $\mathcal{S}=\{s_1, s_2, \cdots, s_M\}$ denotes the $M$-ary constellation set.

The SU extracts the semantic information of the original image through a DL-driven JSCC encoder $E_{\bm{\varphi}}(\cdot)$, with $\boldsymbol{\varphi}$ encapsulating its learnable parameters. The generated semantic representation is $\boldsymbol{w}_s=E_{\bm{\varphi}}(\boldsymbol{x}_s) \in \mathbb{R}^{2k}$. Then, $\bm{w}_s$ is converted into a complex-value signal as $\bm{y}_s=\mathcal{M}_{\mathbb{R}\to\mathbb{C}}(\bm{w}_s)\in\mathbb{C}^k$.

\subsubsection{Heterogeneous MAC}
The symbol signal of the BU and the semantic signal of the SU are transmitted non-orthogonally through~\eqref{eq:mac}. We follow~\cite{10279499} and use \emph{bandwidth ratio} $\rho$ to evaluate the system's bandwidth efficiency as $\rho=k/n$.

Two types of MAC are herein considered: (1) \emph{AWGN-MAC}, where $\boldsymbol{h}_1$ and $\boldsymbol{h}_2$ are all-one vectors; (2) \emph{Rayleigh-MAC}, where the channel coefficients follow the standard
complex Gaussian distribution $\mathcal{CN}(0,1)$ and are independent between the two users. Under slow fading, the CSI remains constant over the transmitted symbol sequence of an image. Under block fading, each transmitted symbol sequence is divided into multiple coherence blocks, where the CSI remains constant within one block and changes independently for the next block.

\subsubsection{Detector}
\begin{figure*}[tbp]
	\centering
	\includegraphics[width=0.95\textwidth]{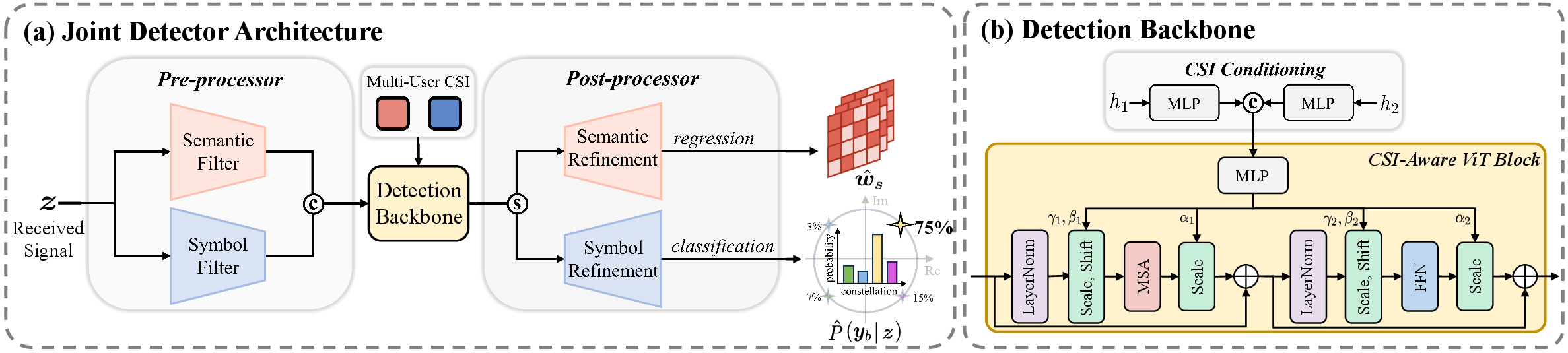}
	\caption{(a) The overall diagram of our detector, which adopts a ``pre-processor''-``backbone''-``post-procesor'' architecture. \textcircled{\textbf{c}} and \textcircled{\textbf{s}} represent the operation of concatenation and split, respectively. (b) The structure of the detection backbone.}
	\label{fig:hjdn}
\end{figure*} 
Upon receiving $\boldsymbol{z}$, the BS aims to reconstruct the continuous semantic representations for the SU, while simultaneously estimating the symbol posterior probabilities for the BU. To achieve this, we design a sophisticated detection network $G_{\bm{\psi}}(\cdot,\cdot)$ to separate the signals of two users in a parallel, joint manner. The detection process can be expressed as $( \hat{\boldsymbol{w}}_s, \hat{\mathbf{Y}}_b)=G_{\bm{\psi}}(\bm{z},\bm{h})$, where $\hat{\boldsymbol{w}}_s\in \mathbb{R}^{2k}$ denotes the restored semantic codeword and $\hat{\mathbf{Y}}_b\in \mathbb{R}^{k\times M}$ is the soft information logit matrix for the digital symbols of the BU.

\subsubsection{Decoder}
For BU, $\hat{\mathbf{Y}}_b$ is converted into the log likelihood ratio (LLR) for channel decoding, followed by source decoding to obtain the reconstructed image as $\hat{\boldsymbol{x}}_b$. For SU, a JSCC decoder $D_{\bm{\theta}}(\cdot)$ is employed to decode the semantic codeword into the image as $\hat{\boldsymbol{x}}_s=D_{\bm{\theta}}(\hat{\bm{w}}_s)$.

\section{Heterogeneous Joint Detection Network}
In this section, we introduce the design of our proposed detection network by detailing its three components: pre-processor, detection backbone, and post-processor. Specifically, the motivation and working principle of HSAM are presented.

\subsection{Overall Architecture}
Fig.~\ref{fig:hjdn}(a) depicts the three stages of the detection process. The first stage is a dual-branch pre-processor, designed to extract the features tailored to the structural properties of each signal modality. The heterogeneous features are then projected into a unified representation space for the subsequent joint detection. The pre-processing can be expressed as
\begin{equation*}
\mathbf{Z}_{\text{joint}}=\left[
\begin{matrix}
	\Phi_{\text{sem}}(\bm{z}_r),\Phi_{\text{bit}}(\bm{z}_r)
\end{matrix}
\right]\in \mathbb{R}^{L\times 2D},
\end{equation*}
where $\Phi_{\text{sem}}(\cdot)$ and $\Phi_{\text{bit}}(\cdot)$ denote the semantic filter and the symbol filter, respectively.

Then, a vision transformer (ViT)~\cite{dosovitskiy2020image}-based network $\mathcal{D}(\cdot,\cdot,\cdot)$ performs collaborative interference cancellation on the joint embedding by adopting the CSI as the conditional information. This joint process can exploit the correlation between two users' signals. The detection output is given by $\hat{\mathbf{Z}}_{\text{joint}}=\mathcal{D}(\mathbf{Z}_{\text{joint}}, \boldsymbol{h}_1, \boldsymbol{h}_2).$

Finally, a multi-task post-processor transforms the detected joint embedding into the user-specific outputs. $\hat{\mathbf{Z}}_{\text{joint}}$ is first partitioned into $\hat{\mathbf{Z}}_{\text{joint}}=[\hat{\mathbf{Z}}_{\text{sem}},\hat{\mathbf{Z}}_{\text{bit}}]$, which is further processed by two independent task heads, $\mathcal{H}_{\text{sem}}(\cdot)$ and $\mathcal{H}_{\text{bit}}(\cdot)$, to obtain:
\begin{align}
	\hat{\bm{w}}_s&=\mathcal{H}_{\text{sem}}(\hat{\mathbf{Z}}_{\text{sem}}),\notag\\
	\hat{\mathbf{Y}}_b&=\mathcal{H}_{\text{bit}}(\hat{\mathbf{Z}}_{\text{bit}}).\notag
\end{align}
\subsection{Modality-Aware Pre-processor}
To overcome the error propagation of SIC-based methods, we propose the joint detection via parallel interference cancellation. However, this implementation is challenging due to the structural heterogeneity: discrete modulation signals are 1D temporal, while semantic features are 3D spatial. This necessitates a dedicated mechanism to bridge the modality discrepancy prior to collaborative interference cancellation.
\begin{figure}[tbp]
	\centering
	\includegraphics[width=0.48\textwidth]{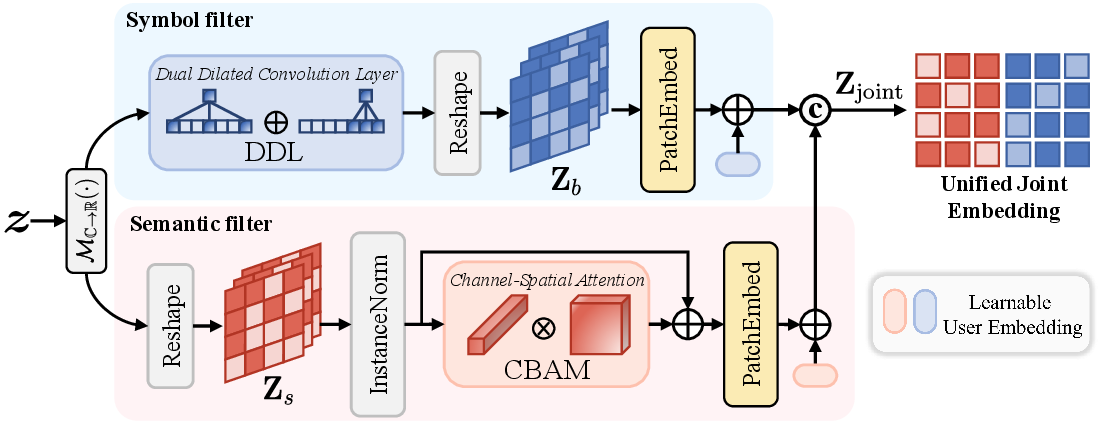}
	\caption{The architecture of the modality-aware pre-processor.}
	\label{fig:preprocessor}
\end{figure}

Therefore, we design a dual-stream pre-processor to tackle two users' signals with modality-specific modules. As shown in Fig.~\ref{fig:preprocessor}, the pre-processing begins with $\bm{z}_r=\mathcal{M}_{\mathbb{C} \to \mathbb{R}}(\bm{z})$. For the semantic filter, $\bm{z}_r$ is first reshaped into a 3D representation $\mathbf{Z}_s \in \mathbb{R}^{H\times W\times C}$, re-projecting the 1D superposed signal into the original semantic space to preserve its inherent spatial correlations. $H$, $W$, and $C$ denote the height, width, and channel dimension of the semantic feature, respectively. Instance normalization is then applied to remove channel-induced statistical artifacts, normalizing $\mathbf{Z}_s$ into $\bar{\mathbf{Z}}_s$. After that, a residual-connected convolutional block attention module (CBAM)~\cite{cbam} extracts the semantic features from the superposed signal. CBAM can simultaneously model channel and spatial dependencies, enabling adaptive refinement of semantic features under heterogeneous interference. These processes can be described as
\begin{align*}
\bar{\mathbf{Z}}_s&=\text{IN}(\text{Reshape}_{\text{1D}\to\text{3D}}(\bm{z}_r)),\notag\\
\tilde{\mathbf{Z}}_s&=\mathrm{CBAM}(\bar{\mathbf{Z}}_s)+\bar{\mathbf{Z}}_s.
\end{align*}

Meanwhile, the symbol filter retains the natural 1D structure of the superposed signal. We apply several dual dilated layers (DDLs)~\cite{ddconv} for feature extraction, which perform 1D dilated convolutions to fuse the multi-scale temporal representation from $\bm{z}_r$. After that, we reshape the temporal sequence into 3D features to obtain $\mathbf{Z}_b\in\mathbb{R}^{H\times W\times C}$ as
\begin{align*}
\bm{z}_b&=\text{DDL}(\bm{z}_r),\notag\\
\mathbf{Z}_b&=\text{Reshape}_{\text{1D} \to \text{3D}}(\bm{z}_b).
\end{align*}

To enable the ViT backbone to perform collaborative interference cancellation, $\tilde{\mathbf{Z}}_s$ and $\mathbf{Z}_b$ are projected into a unified representation space via $p\times p$ patch embedding operations, yielding $\mathbf{Z}_\text{sem}, \mathbf{Z}_\text{bit} \in \mathbb{R}^{L\times D}$, where $L = HW/p^2$. These two embeddings are augmented with user-specific learnable embeddings $\mathbf{U}_\text{sem}, \mathbf{U}_\text{bit}$ and channel-wise concatenated to form the unified joint representation $\mathbf{Z}_{\text{joint}}\in\mathbb{R}^{L\times 2D}$:
\begin{equation*}
	\mathbf{Z}_{\text{joint}}=\left[
	\begin{matrix}
		\mathbf{Z}_{\text{sem}}+\mathbf{U}_{\text{sem}}, \mathbf{Z}_{\text{bit}}+\mathbf{U}_{\text{bit}}
	\end{matrix}
	\right].
\end{equation*}

$\mathbf{Z}_{\text{joint}}$ can be viewed as $L$ hybrid tokens, where the first half channels belong to SU and the second half channels belong to BU. We prefer channel-wise concatenation over sequence-wise one since it maintains the original token length, avoiding the quadratic complexity growth of self-attention. Besides, it ensures a positional alignment between two users' embeddings, which provides a structural prior for ViT. Note that the 3D reshaping in the symbol filter changes the temporal structure of BU's symbols. Its structural recovery is the central task of HSAM, which will be introduced in Section~\ref{sec:hsam}.

\subsection{CSI-Aware Detection Backbone}
Due to the challenge of heterogeneous detection, a powerful neural network is required to remove the inter-user interferences. To this end, we utilize a large-scale ViT as the detection backbone. Moreover, a CSI injection mechanism is essential in the fading channel scenario. Inspired by the diffusion transformer (DiT)~\cite{Peebles_2023_ICCV}, we adopt the adaptive layer norm with zero initialization (adaLN-Zero) to fuse the channel gains into the detection process. The workflow is depicted in Fig.~\ref{fig:hjdn}(b).

When the framework is deployed in the fading channel environment, the channel states of two users are first projected into the embedding space and concatenated to form the CSI condition $\bm{h}_{\text{joint}}\in\mathbb{R}^{2D}$, which can be expressed as
\begin{equation*}
\bm{h}_{\text{joint}}=[\Phi_{\text{CSI}, 1}(\boldsymbol{h}_1), \Phi_{\text{CSI}, 2}(\boldsymbol{h}_2)],
\end{equation*}
where $\Phi_{\text{CSI}, 1}(\cdot), \Phi_{\text{CSI}, 2}(\cdot)$ denotes two CSI pre-processors. After that, we can obtain the affine and gating parameters in $i$-th CSI-aware ViT block for different MAC types. Let $k \in \{1, 2\}$ denote the operations for the multi-head self-attention (MSA) and feed-forward network (FFN) modules in the ViT, respectively. We have 
$$[\bm{\gamma}_k^{(i)}, \bm{\beta}_k^{(i)}, \bm{\alpha}_k^{(i)}] = \begin{cases} [\mathbf{0}, \mathbf{0}, \mathbf{1}], & \text{under AWGN-MAC}, \\ \text{MLP}_k^{(i)}(\bm{h}_{\text{joint}}), & \text{under Rayleigh-MAC}, \end{cases}$$
where $\text{MLP}_k^{(i)}(\cdot)$ represents the $k$-th multi-layer perceptron (MLP) and $\mathbf{0}, \mathbf{1}$ denote the all-zero and all-one vectors with $2D$ dimensions, respectively. These CSI conditioning parameters serve as the guidance for the interference cancellation process.

Then, the joint user embedding $\mathbf{Z}_{\text{joint}}$ is integrated with the sequence information by adding positional encoding vectors, becoming $\mathbf{Z}^{(1)}$. We adopt $N$ consecutive ViT blocks to iteratively restore two users' signals from the interference and noise, followed by a layer normalization to obtain the output. Specifically, in the $i$-th block, the update of the joint embedding can be expressed as
\begin{align*}
\tilde{\mathbf{Z}}^{(i)}&=\text{LN}(\mathbf{Z}^{(i)}) \odot (\mathbf{1} + \bm{\gamma}_1^{(i)}) + \bm{\beta}_1^{(i)},\notag\\
\mathbf{Z}_{\text{mid}}^{(i)}&=\mathbf{Z}^{(i)} + \bm{\alpha}_1^{(i)} \odot \text{MSA}(\tilde{\mathbf{Z}}^{(i)}),\notag\\
\tilde{\mathbf{Z}}^{(i+1)}&=\text{LN}(\mathbf{Z}_{\text{mid}}^{(i)}) \odot (\mathbf{1} + \bm{\gamma}_2^{(i)}) + \bm{\beta}_2^{(i)},\notag\\
\mathbf{Z}^{(i+1)}&=\mathbf{Z}_{\text{mid}}^{(i)} + \bm{\alpha}_2^{(i)} \odot \text{FFN}(\tilde{\mathbf{Z}}^{(i+1)}),
\end{align*}
where $\odot$ denotes the element-wise product and $\text{LN}(\cdot)$ denotes the layer normalization. Note that under the AWGN-MAC scenario, the above operation reduces to the standard unconditional ViT.

Since the channel-wise concatenation is performed on $\mathbf{Z}_{\text{sem}}$ and $\mathbf{Z}_{\text{bit}}$ to form the ViT embedding, we note that MSA computes the attention between hybrid tokens rather than between two users. Then, the features between the SU and the BU are aggregated via FFN. Multiple stacked blocks provide sufficient model capacity for the detector to learn complicated patterns of the superposed signal, thereby removing the interference and restoring each user's signal.

\subsection{Multi-Task Post-processor}
\begin{figure}[tbp]
	\centering
	\includegraphics[width=0.48\textwidth]{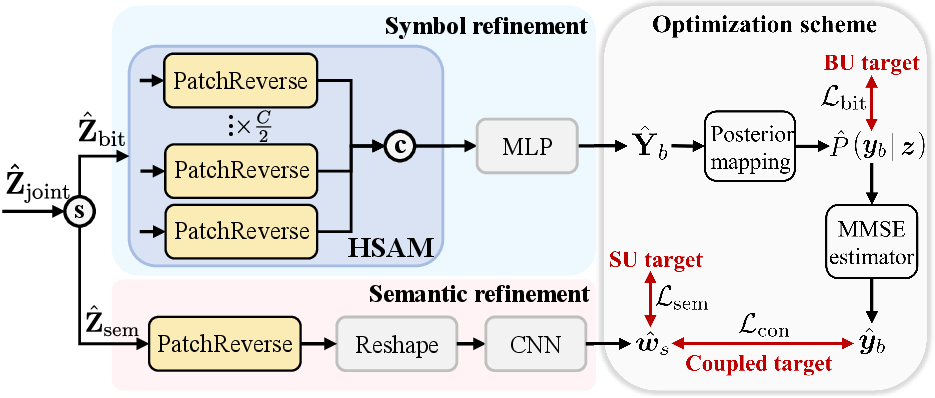}
	\caption{The architecture of our proposed multi-task post-processor, along with the optimization targets.}
	\label{fig:post}
\end{figure}
Following the collaborative interference cancellation, the final post-processing module is tasked with converting the refined hybrid embedding $\hat{\mathbf{Z}}_{\text{joint}}$ into user-specific outputs. 

As depicted in Fig.~\ref{fig:post}, the output of the detection backbone is split in the channel dimension to obtain $\hat{\mathbf{Z}}_{\text{sem}}\in \mathbb{R}^{L\times D}$ and $\hat{\mathbf{Z}}_{\text{bit}}\in \mathbb{R}^{L\times D}$. Then, we apply two refinement networks  $\mathcal{H}_{\text{sem}}(\cdot)$ and $\mathcal{H}_{\text{bit}}(\cdot)$ to obtain the desired outputs. The semantic refinement begins with a patch reverse merging that upsamples the semantic embedding, which is then reshaped into the original 3D structure. After that, a lightweight convolution neural network (CNN) is implemented to reconstruct the final semantic representation $\hat{\bm{w}}_s$. Finally, it will be reconstructed to the image by JSCC decoder as $\hat{\bm{x}}_s=D_{\bm{\theta}}(\hat{\bm{w}}_s)$.

For BU, the goal is to estimate the posterior probability of the transmitted digital symbols. First, a heterogeneous symbol alignment module (HSAM) restores the symbol features from the joint embedding domain to the temporal domain, obtaining $\hat{\mathbf{Z}}_b\in\mathbb{R}^{k\times D}$. Its detailed design will be introduced later. Then, a MLP transforms the symbol features $\hat{\mathbf{Z}}_b$ into the symbol logits $\hat{\mathbf{Y}}_b\in \mathbb{R}^{k\times M}$ for symbol classification, where $M$ is the modulation order. The above process can be expressed as
\begin{align*}
\hat{\mathbf{Z}}_b&=\text{HSAM}(\hat{\mathbf{Z}}_{\text{bit}}),\\
\hat{\mathbf{Y}}_b&=\text{MLP}(\hat{\mathbf{Z}}_b).
\end{align*}
With $\hat{\mathbf{Y}}_b$, the posterior probability for the $i$-th symbol of $\bm{y}_b$ corresponding to the $m$-th constellation point in $\mathcal{S}$ is given by a Softmax function:
\begin{equation*}
\hat{P}(y_{b,i}=s_m|\bm{z},\bm{h})=\frac{\text{exp}([\hat{\mathbf{Y}}_b]_{i,m})}{\sum_{n=1}^M \text{exp}([\hat{\mathbf{Y}}_b]_{i,n})},\quad i=1,2,\cdots, k.
\end{equation*}

The bit-level receiver typically adopts LLR as the soft information for error correction. However, the interference that BU encounters is a non-Gaussian, continuously-valued semantic features $\bm{y}_s$. Consequently, an analytical interference model becomes intractable, which hinders the conventional LLR computation. In contrast, through data-driven training, our detector can learn an accurate symbol posterior probability model in the presence of heterogeneous interference. This enables a direct mapping from $\hat{\mathbf{Y}}_b$ to LLRs and contributes to a more accurate soft decision for the channel decoder. For the $q$-th bit of the $i$-th symbol, the LLR value is derived as
\begin{align}
\text{LLR}_{i,q}&=\ln\left(\frac{\sum_{s_{m}\in\mathcal{S}_{q}^{(0)}}\hat{P}(y_{b,i}=s_{m}|\bm{z},\bm{h})}{\sum_{s_{m}\in\mathcal{S}_{q}^{(1)}}\hat{P}(y_{b,i}=s_{m}|\bm{z},\bm{h})}\right)\notag\\
&=\ln\left(\frac{\sum_{s_{m}\in\mathcal{S}_{q}^{(0)}}\text{exp}([\hat{\mathbf{Y}}_b]_{i,m})}{\sum_{s_{m}\in\mathcal{S}_{q}^{(1)}}\text{exp}([\hat{\mathbf{Y}}_b]_{i,m})}\right),\notag
\end{align}
where $\mathcal{S}_{q}^{(0)}$ and $\mathcal{S}_{q}^{(1)}$ denote the subsets of constellation points in $\mathcal{S}$ whose $q$-th bit value is $0$ and $1$, respectively. These calculated LLRs are then fed into the channel decoder to recover the original bit stream transmitted by BU. After that, the conventional image decoder can restore the image $\hat{\bm{x}}_b$.

\subsection{Heterogeneous Symbol Alignment Module}\label{sec:hsam}
In the proposed joint detector, the modality discrepancy between BU and SU necessitates a unified embedding space to accommodate the two users' signals. However, it introduces a critical challenge for BU: the original temporal structure of the symbol sequence is subjected to two structure-variant operations in the pre-processor. Specifically, the reshaping operation folds the 1D temporal symbols into the 3D spatial-channel coordinate system, and the subsequent patch embedding further aggregates spatially-adjacent but temporally-distributed symbols into a single token. Consequently, the explicit symbol-wise temporal ordering is obscured in the joint embedding $\hat{\mathbf{Z}}_{\text{joint}}$, posing a direct risk to accurate symbol-wise posterior estimation and bit-level detection performance.

To address this heterogeneity-induced misalignment, we propose HSAM, a dedicated post-processing component to project BU's symbol representation from the unified embedding domain back into its original temporal domain. Given the detected bit embedding $\hat{\mathbf{Z}}_{\text{bit}}\in\mathbb{R}^{L\times D}$ produced by the ViT backbone, HSAM outputs an unfolded feature sequence $\hat{\mathbf{Z}}_b\in\mathbb{R}^{k\times D}$, where each of the $k$ feature vectors is guaranteed to contain complete and distinct information of its corresponding transmitted symbol in $\bm{y}_b\in\mathcal{S}^{k}$. This is necessary for the subsequent MLP classification head to accurately estimate the symbol-wise posterior logits $\hat{\mathbf{Y}}_b$, and thus ensures the reliability of soft demodulation at BU.
\begin{figure}[tbp]
	\centering
	\includegraphics[width=0.48\textwidth]{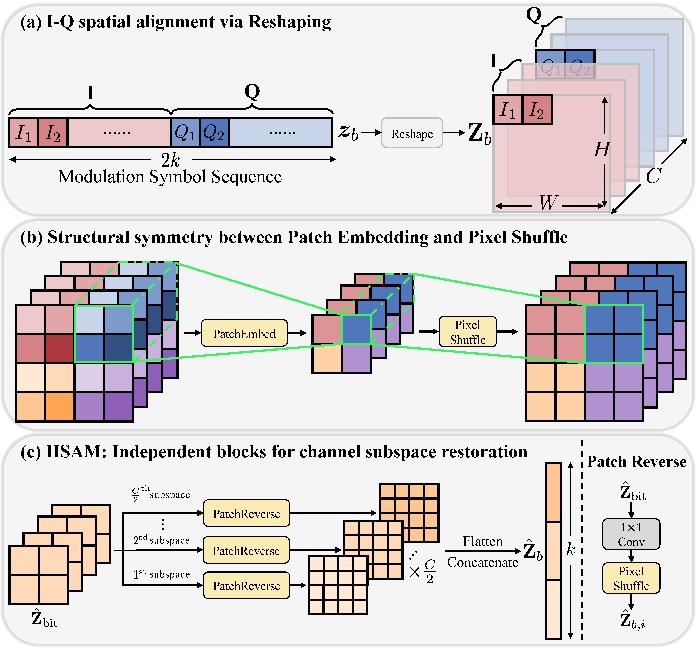}
	\caption{The illustration of three essential operations relevant to BU in our detection network. (a) The reshaping operation in the symbol filter $\Phi_{\text{bit}}(\cdot)$. (b) The relationship between the patch embedding layer in the symbol filter $\Phi_{\text{bit}}(\cdot)$ and the pixel shuffle layer in HSAM. (c) The necessity of $C/2$ independent patch reverse blocks in HSAM.}
	\label{fig:hsam}
\end{figure}

The design of HSAM is motivated by the structural symmetry between patch embedding and pixel shuffle operation~\cite{Shi_2016_CVPR}, which is demonstrated in Fig.~\ref{fig:hsam}(b). Specifically, while patch embedding fuses the $p\times p$ neighboring elements into a single token, pixel shuffle inverts this operation by recovering the $p \times p$ spatial neighborhood from the channel axis of a single token. HSAM applies $C/2$ parallel patch reverse merging blocks, each consisting of a $1\times 1$ convolution layer and a $p\times p$ pixel shuffle layer. The $i$-th patch reverse merging block generates a symbol unit $\hat{\mathbf{Z}}_{b,i}\in\mathbb{R}^{H\times W\times D}$, which is then flattened to $\bar{\mathbf{Z}}_{b,i}\in \mathbb{R}^{(HW)\times D}$ that represents $HW$ temporal symbols with $D$ features. By stacking the outputs of all $C/2$ blocks, HSAM produced the unfolded symbol features as
$$\hat{\mathbf{Z}}_b=\text{HSAM}(\hat{\mathbf{Z}}_{\text{bit}}) =
[\bar{\mathbf{Z}}_{b,1};\bar{\mathbf{Z}}_{b,2}; \dots; \bar{\mathbf{Z}}_{b,C/2}] \in \mathbb{R}^{(\frac{HWC}{2}) \times D},$$
where we note that $2k=HWC$. To establish the alignment guarantee of HSAM, we meticulously analyze the structural transformations undergone by BU's symbol features throughout the detection process, with particular attention to how temporal information is encoded and preserved.

Let $t\in\{0,1,\cdots,k-1\}$ denote the temporal index of BU's transmitted symbols $\bm{y}_b\in\mathcal{S}^{k}$. The initial detection input is $\bm{z}_r \in \mathbb{R}^{2k}$, where the first and second halves correspond to the $\mathbf{I}$ and $\mathbf{Q}$ components, respectively. The 1D convolution $\text{DDL}(\cdot)$ preserves the temporal structure and outputs $\bm{z}_b \in \mathbb{R}^{2k}$. Subsequently, $\text{Reshape}_{\text{1D}\to\text{3D}}(\cdot)$ maps the $i$-th index of the element in $\bm{z}_b$ to a spatial-channel coordinate $(h,w,c)$ via a deterministic mapping $\Psi: \mathbb{Z} \to \mathbb{Z}^3$, constructed as $h = \lfloor i/W \rfloor \pmod H$, $w = i \pmod W$, and $c = \lfloor i/(HW) \rfloor$. A key property of this mapping is that it satisfies\footnote{Without loss of generality, we assume the channel dimension $C$ of the semantic feature is an even number.}
\begin{equation*}
\Psi(t+k) = \Psi(t) + (0, 0, \frac{C}{2}),\quad t\in\{0,1,\cdots,k-1\},
\end{equation*}
which indicates that the $\mathbf{I}$ and $\mathbf{Q}$ component of the $t$-th symbol are projected into the identical spatial location $(h, w)$, separated by a fixed channel offset $C/2$. Fig.~\ref{fig:hsam}(a) illustrates this property. In this way, the paired $\mathbf{I}$-$\mathbf{Q}$ components from the same temporal index are aligned in the spatial domain of $\mathbf{Z}_b$, which enables the following patch embedding operation to capture the paired features within its receptive field.

Thereafter, the patch embedding layer aggregates the symbol features within a $p\times p$ spatial window into one token, producing $\tilde{\mathbf{Z}}_b\in\mathbb{R}^{(H/p)\times(W/p)\times D}$. Since multiple temporally distinct symbols are mixed in the token domain, the explicit one-to-one temporal correspondence required by BU demodulation becomes obscured. Here, we apply the patch reverse merging layer to restore the BU symbols from the token domain back to the temporal domain. The core operation is pixel shuffling, which performs the inverse symbol rearrangement of patch embedding so that the local symbols mixed in each token are mapped into their original spatial locations in $\mathbf{Z}_b$.

However, a single patch reverse merging layer cannot disentangle the symbols across the channel dimension at each spatial coordinate. Therefore, as shown in Fig.~\ref{fig:hsam}(c), HSAM employs $C/2$ independent patch reverse merging blocks, so that each block can operate on a distinct channel subspace to retrieve the target temporal symbols. By stacking the outputs of these blocks, we can obtain the unfolded feature sequence $\hat{\mathbf{Z}}_b \in \mathbb{R}^{k \times D}$, whose temporal order is aligned with that of the transmitted symbol signal $\mathbf{y}_b$. This feature sequence provides the subsequent MLP classifier with the aligned symbols for estimating the symbol-wise posterior logits $\hat{\mathbf{Y}}_b$.

\begin{figure}[tbp]
	\centering
	\includegraphics[width=0.48\textwidth]{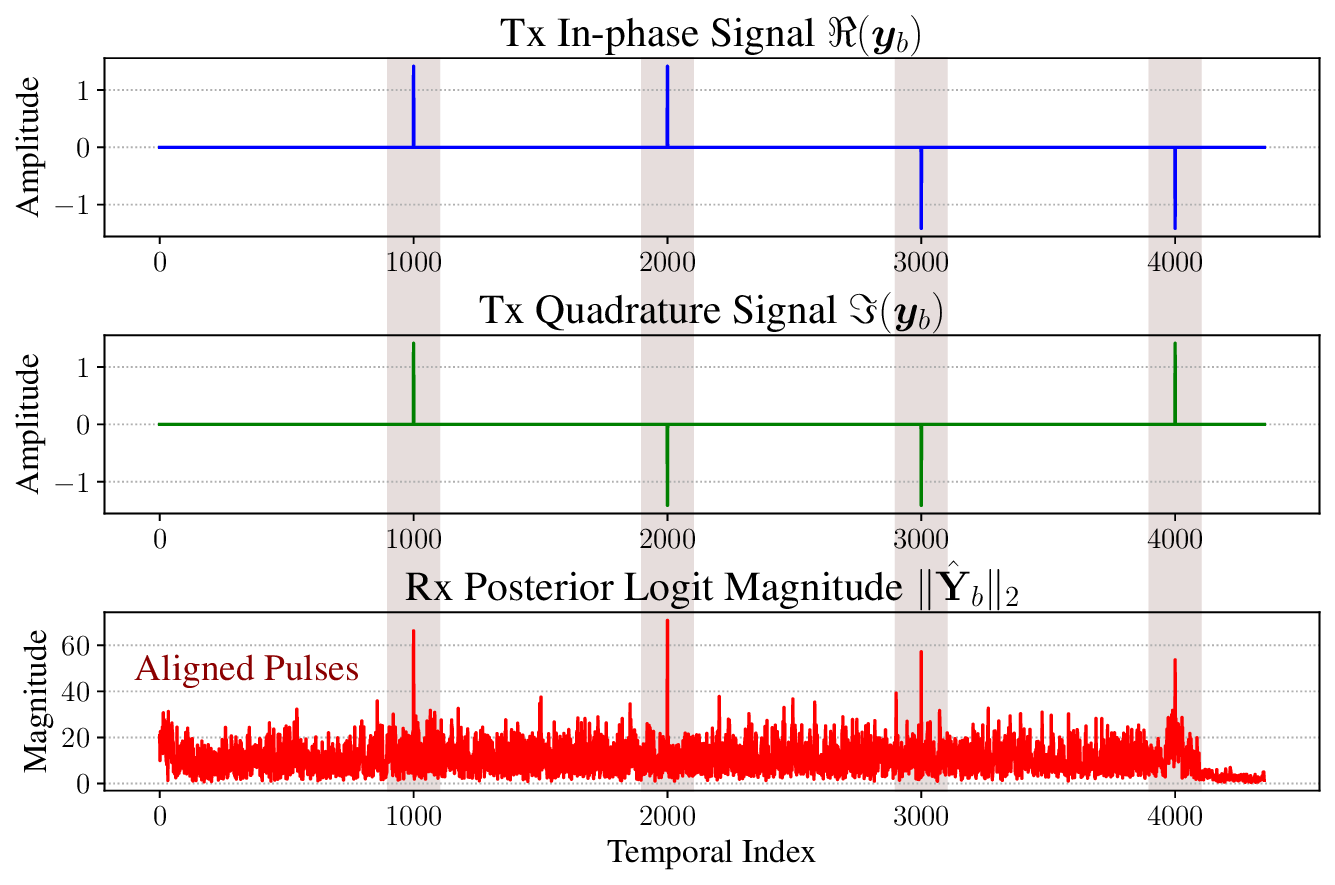}
	\caption{Toy example of the symbol alignment of HSAM.}
	\label{fig:toy_example}
\end{figure}

To empirically illustrate the symbol alignment behavior of HSAM, we present a toy example in Fig.~\ref{fig:toy_example}, where we set the transmitted symbol sequence $\bm{y}_b$ as four sparse pulses. It can be observed that the magnitude of the estimated posterior logits $\Vert\hat{\mathbf{Y}}_b\Vert_2$ exhibits clear peaks that are aligned precisely with the transmitted pulse indices, confirming that HSAM correctly projects the temporal symbol information from the token domain back into the temporal domain. The ablation study in Sec.~\ref{subsec:ablation} further verifies the effectiveness of HSAM in reducing the bit error rate (BER) of the BU and accelerating the training convergence.

\section{Implementation Strategy}
\subsection{Optimization Target Design}
Our detection framework aims to jointly restore the signals of two heterogeneous users from the received superposed signal $\bm{z}$, which formulates a multi-task objective. As described in \eqref{eq:bu_objective} and \eqref{eq:su_objective}, we choose cross-entropy loss for BU to estimate the symbol posterior probability, and MSE for SU to predict the transmitted semantic representation. While these two losses serve as the basic objectives for users, they are optimized independently without exploiting the correlation between the BU and the SU, which could lead to performance loss.

Therefore, we further leverage the connections between the observation $\bm{z}$ and the two users' signals to refine the detected results. Note that conventional SIC first decodes the weak user, then subtracts it from the received superposed signal to decode the strong user. Here, we implicitly incorporate the SIC constraint into our objective by imposing a physical consistency in \eqref{eq:mac}:
\begin{equation} \label{eq:consistency_loss}
\mathcal{L}_{\text{con}}=\frac{1}{\sigma_n^2}\Vert \sqrt{P}_1\boldsymbol{h}_1\odot\hat{\bm{y}}_s+\sqrt{P}_2\boldsymbol{h}_2\odot\hat{\bm{y}}_b-\bm{z}\Vert_2^2,
\end{equation}
where $\hat{\bm{y}}_s=\mathcal{M}_{\mathbb{R}\to\mathbb{C}}(\hat{\bm{w}}_s)$ and $\hat{\bm{y}}_b$ denotes the detected symbol signals of BU. The $\sigma_n^2$ in the denominator reflects the residual which is introduced by AWGN. This loss can balance the tasks between two users and enhance the joint detection ability. As long as the detector's outputs do not meet the superposition consistency, \eqref{eq:consistency_loss} produces a gradient to regularize the detection results.

Since a soft decision is performed on the BU, $\hat{\bm{y}}_b$ needs to be derived from the estimated posterior probability $\hat{P}(\boldsymbol{y}_b|\boldsymbol{z},\bm{h})$. Simply choosing the symbol with maximum probability is non-differentiable and will prevent the gradient backpropagation. Besides, it does not fully exploit the soft information. Instead, we calculate a soft expectation of the symbol as
\begin{align}\label{eq:soft_expectation}
		\hat{y}_{b,i}=\mathbb{E}\left[y_{b,i}|\bm{z},\bm{h} \right]
		=\sum_{m=1}^{M}s_m\cdot\hat{P}(y_{b,i}=s_m|\bm{z},\bm{h}),
\end{align}
which is an MMSE estimator of the transmitted symbol signal of BU. As~\eqref{eq:soft_expectation} is differentiable, it ensures that the gradient of \eqref{eq:consistency_loss} can flow to the symbol detection module. Hence, the overall loss function of heterogeneous detection can be expressed as
\begin{equation}\label{eq:overall_loss}
	\mathcal{L}_{d}=\mathcal{L}_{\text{bit}} + \lambda_1 \mathcal{L}_{\text{sem}} + \lambda_2 \mathcal{L}_{\text{con}},
\end{equation}
where $\lambda_1$ and $\lambda_2$ represent the loss coefficients.
\subsection{Multi-stage Training Scheme}
\begin{algorithm}[t]
\caption{Three-Stage Training Strategy}
\label{alg:training}
\KwIn{
  Image dataset $\mathcal{X}$;
  Channel noise power $\sigma_n^2$;
  CSI $(h_1, h_2)$;
  BU's constellation set $\mathcal{S}$;
}
\KwOut{
  Optimized parameters of semantic encoder, semantic decoder, and detector
  $(\bm{\varphi}, \bm{\theta}, \bm{\psi}$)\;
}

\textbf{Stage I: Pre-training Semantic VAE}\;
Initialize $(\bm{\varphi}, \bm{\theta})$ randomly\;
\For{each epoch in Stage~I}{
  Sample a batch data $\bm{x}_s \sim \mathcal{X}$, channel noise
  $\bm{n} \sim \mathcal{CN}(0, \sigma_n^2)$, and CSI $h_1$\;
  Encode and receive
  $\hat{\bm{y}}_s \gets h_1\cdot\mathcal{M}_{\mathbb{R}\to\mathbb{C}}\!\big(E_{\bm{\varphi}}(\bm{x}_s)\big)+\bm{n}$\;
  Decode
  $\hat{\bm{x}}_s \gets D_{\bm{\theta}}\!\big(\mathcal{M}_{\mathbb{C}\to\mathbb{R}}(\hat{\bm{y}}_s)\big)$\;
  Update $(\bm{\varphi}, \bm{\theta})$ by minimizing \eqref{eq:stage1loss}\;
}

\textbf{Stage II: Training the Detection Network}\;
Initialize and freeze $\bm{\varphi}$ trained in Stage I; initialize $\bm{\psi}$ randomly\;
\For{each epoch in Stage~II}{
  Sample a batch SU data $\bm{x}_s \sim \mathcal{X}$, channel noise
  $\bm{n} \sim \mathcal{CN}(0, \sigma_n^2)$, and CSI $h_1, h_2$\;
  Sample a batch BU data $\bm{y}_b$ uniformly i.i.d. from $\mathcal{S}$\;
  Encode
  $\bm{w}_s \gets E_{\bm{\varphi}}(\bm{x}_s)$;
  $\bm{y}_s \gets \mathcal{M}_{\mathbb{R}\to\mathbb{C}}(\bm{w}_s)$\;
  Receive the superposed signal $\bm{z}$ by \eqref{eq:mac}\;
  Detect $(\hat{\mathbf{Y}}_b, \hat{\bm{w}}_s) \gets G_{\bm{\psi}}(\bm{z})$\;
  Update $\bm{\psi}$ by minimizing \eqref{eq:overall_loss}\;
}
\textbf{Stage III: End-to-end Fine-tuning}\;
Initialize $(\bm{\varphi}, \bm{\theta}, \bm{\psi})$ trained in Stage I and II\;
\For{each epoch in Stage~III}{
  Sample a batch data $\bm{x}_s \sim \mathcal{X}$, channel noise
  $\bm{n} \sim \mathcal{CN}(0, \sigma_n^2)$, and CSIs $h_1, h_2$\;
  Sample a batch BU data $\bm{y}_b$ uniformly i.i.d. from $\mathcal{S}$\;
  Encode
  $\bm{w}_s \gets E_{\bm{\varphi}}(\bm{x}_s)$;
  $\bm{y}_s \gets \mathcal{M}_{\mathbb{R}\to\mathbb{C}}(\bm{w}_s)$\;
  Receive the superposed signal $\bm{z}$ by \eqref{eq:mac}\;
  Detect $(\hat{\mathbf{Y}}_b, \hat{\bm{w}}_s) \gets G_{\bm{\psi}}(\bm{z})$\;
  Decode $\hat{\bm{x}}_s \gets D_{\bm{\theta}}(\hat{\bm{w}}_s)$\;
  Update $(\bm{\varphi},\bm{\theta},\bm{\psi})$ by minimizing \eqref{eq:finetune_loss}\;
}

\end{algorithm}

Given the intricate architecture of the heterogeneous NOMA framework and sophisticated interference between the SU and the BU, a naive end-to-end training usually suffers from gradient conflicts and struggles to converge. To this end, we design a three-stage training scheme that progressively optimizes different modules, facilitating the global convergence of the system. The entire training process is described in Algorithm~\ref{alg:training}.

In the first stage, we only train the semantic codec of the SU under a single-user scenario in order to activate the semantic link. The MSE between the original image and the decoded image is the primary loss. Furthermore, a latent space regularization term is added to promote the continuity of the semantic space. Denote $q_{\bm{\varphi}}(\bm{w}_s|\bm{x}_s)$ the stochastic semantic encoder. Similar to variational autoencoder (VAE)~\cite{kingma2013auto}, we optimize the KL divergence between $q_{\bm{\varphi}}(\bm{w}_s|\bm{x}_s)$ and a standard Gaussian prior distribution.
The loss function is a weighted sum of the MSE and a latent regularizer term:
\begin{equation}\label{eq:stage1loss} 
\mathcal{L}_{\text{stage1}}= \Vert \bm{x}_s-\hat{\bm{x}}_s\Vert_2^2 + \lambda_{\text{reg}} D_{KL}(q_{\bm{\varphi}}(\bm{w}_s|\bm{x}_s)\Vert\mathcal{N}(0, \mathbf{I}_{2k})),
\end{equation}
where $\lambda_{\text{reg}}$ is the loss coefficient. Optimizing this KL term contributes to a compact semantic latent space that can mitigate the impact of BU perturbations while simultaneously rendering the semantic interference more predictable, making it easier to detect the BU's signal.

Thereafter, we freeze the weights of the trained semantic codec and insert our detection network into the framework to be trained. To generate the BU's transmitted signal, we perform i.i.d. sampling from the constellation set $\mathcal{S}$ uniformly to obtain a $k$-length complex-value vector $\bm{y}_s$. Then, we apply~\eqref{eq:overall_loss} as the loss function.

Through the above two-stage training, the entire framework gains basic transmission abilities but still lacks end-to-end optimality. To bridge this gap, we initiate the final global fine-tuning stage by training all modules. This enables the semantic decoder to adapt to the modified semantic feature distribution output by our detector. Meanwhile, because BU symbols are randomly sampled during training, the loss gradient will update the JSCC encoder under the distribution of superposed BU symbols. In this way, the SU learns to produce a semantic representation that is more compatible with the distribution of BU symbols, thereby benefiting the joint detection at the receiver. The loss function is formulated as
\begin{equation}\label{eq:finetune_loss} 
	\mathcal{L}_{\text{stage3}}= \Vert \bm{x}_s-\hat{\bm{x}}_s\Vert_2^2 + \mathcal{L}_{\text{bit}}.
\end{equation}

\subsection{Practical Alignment of Heterogeneous Streams}
In practical uplink NOMA transmission, the data sizes of different users are dynamic and usually unequal. For HJ-NOMA, the source coding of the BU yields variable-length bitstreams across different images, which could result in a length mismatch between the heterogeneous users. Denote the complete data stream length of the BU and the SU by $k_{\mathrm{BU}}$ and $k_{\mathrm{SU}}$, respectively. In the case where $k_{\mathrm{BU}}\neq k_{\mathrm{SU}}$, we apply an adaptive alignment strategy depending on the relative signal lengths of the two users.

\subsubsection{$k_{\mathrm{BU}} > k_{\mathrm{SU}}$}
We adopt a hybrid NOMA-OMA transmission scheme. Specifically, the BU's signal $\bm{y}_b$ is partitioned into non-orthogonal symbols $\bm{y}_b^{N}\in\mathbb{C}^{k_{\mathrm{SU}}}$ and the remaining orthogonal symbols $\bm{y}_b^{O}\in\mathbb{C}^{k_{\mathrm{BU}} - k_{\mathrm{SU}}}$. While $\bm{y}_b^{N}$ is transmitted with the SU symbols through non-orthogonal superposition coding, $\bm{y}_b^{O}$ is transmitted as an orthogonal tail or scheduled in a subsequent frame.

\subsubsection{$k_{\mathrm{BU}} < k_{\mathrm{SU}}$}
We adopt a continuous packet transmission scheme, where the remaining interval of the BU data can be occupied by the symbols from a subsequent BU packet. In our image-level simulation, where each image is evaluated independently, we emulate this packet continuation mechanism by appending
$k_{\mathrm{SU}}-k_{\mathrm{BU}}$ randomly generated constellation
symbols to the current BU signal so that the signal lengths of the two users are aligned.

Note that any orthogonal tail is included in the total channel uses. Under the scenario of continuous packet traffic, the appended symbols represent the upcoming BU data, which are independent of the currently transmitted image. However, if there is no subsequent BU packet arrival, transmitting dummy symbols could reduce the spectral efficiency gain of NOMA. In such cases, it is more appropriate to reschedule the user pairing or switch to orthogonal transmission.

\section{Numerical Results}
In this section, extensive experiments on the image transmission task are conducted to verify the superiority of HJ-NOMA over existing methods under diverse channel conditions. Moreover, ablation studies on HSAM, $\mathcal{L}_{\text{con}}$, and Stage III fine-tuning validate their effectiveness, with visualizations and complexity analysis also presented.

\subsection{Experimental Setup}
\subsubsection{Datasets}
To comprehensively evaluate the performance, two testing datasets are considered in our experiments: Kodak24~\cite{kodak}, which contains 24 RGB images with a resolution of $768\times512$, and CLIC2024~\cite{clic2024}, which contains 32 RGB images with 2K resolution. The model is trained and validated on DIV2K~\cite{div2k}, which contains 800 images in the training set and 100 images in the validation set with 2K resolution. During training, the images are randomly cropped into $256\times256$.

\subsubsection{Model Details}
For BU, we implement VVC~\cite{vvc} image coding, LDPC~\cite{ldpc} channel coding, and 4QAM modulation as the SSCC scheme. Benefited from the state-of-the-art (SOTA) H.266 video coding standard, VVC outperforms H.265-based BPG and classic JPEG in much higher coding efficiency. The LDPC blocklength is set as 512 bits, with a belief propagation-based decoding algorithm applied. For SU, the semantic codec adopts a CNN-based architecture from~\cite{10279499}. For the detection network, we set $N=12$, the ViT embedding dimension $D=576$, MSA head number $H=12$, and the patch size $p=2$.

The batch size is 12 and the epochs in three training stages are $[800, 1600, 700]$. Adam optimizer~\cite{adam} is used. We first linearly warmup the learning rate from $3\times10^{-6}$ to $3\times10^{-4}$, then apply a cosine annealing scheduler to decay it to $3\times10^{-5}$. The loss weights are $\lambda_{\text{reg}}=0.001, \lambda_1=1, \lambda_2=0.1$. Unless otherwise specified, we train a separate model for evaluation for each combination of SNR, power allocation, $\rho$, and channel type. The cross-condition generalization will be studied in Sec.~\ref{subsec:zeroshot}, where we test the model under out-of-distribution channel conditions without retraining or fine-tuning.

\begin{figure}[tbp]
	\centering
	\includegraphics[width=0.4\textwidth]{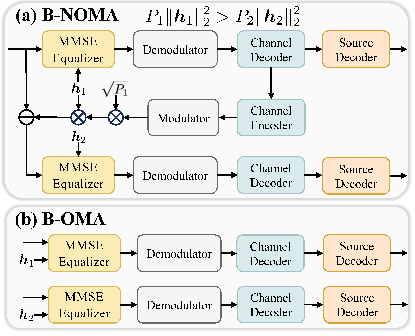}
	\caption{The detection diagrams of baselines. (a) B-NOMA, which assumes User 1 is the strong user. (2) B-OMA.}
	\label{fig:baseline_diagram}
\end{figure} 

\subsubsection{Baseline Schemes}
\begin{figure*}[tbp]
	\centering
	\begin{minipage}[htbp]{0.24\linewidth}
		\centering
		\subfloat[]{
			\label{fig:snr_user1_kodak_awgn}
			\centering
			\includegraphics[width=1\textwidth]{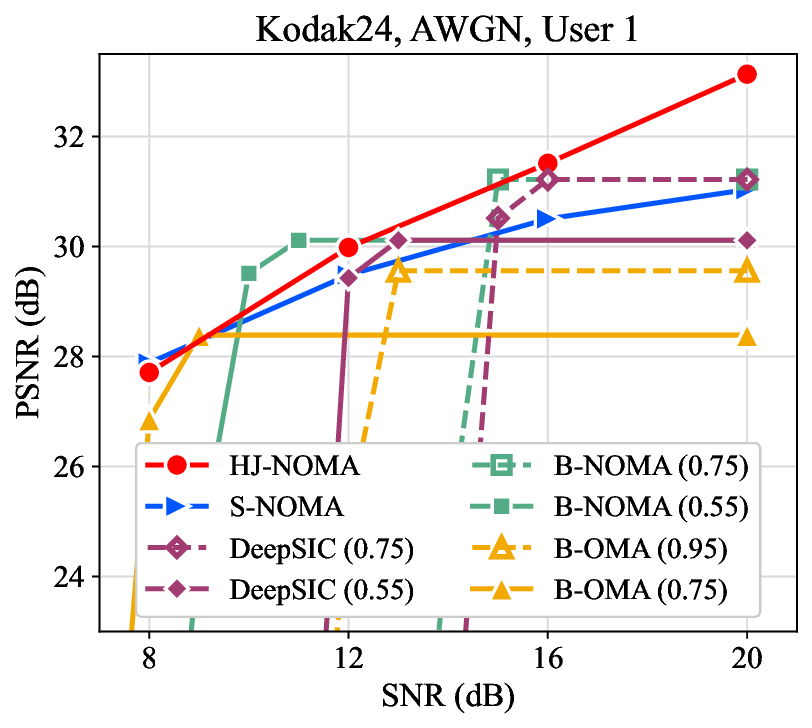}
		}
	\end{minipage}
	\begin{minipage}[htbp]{0.24\linewidth}
		\centering
		\subfloat[]{
			\label{fig:snr_user2_kodak_awgn}
			\centering
			\includegraphics[width=1\textwidth]{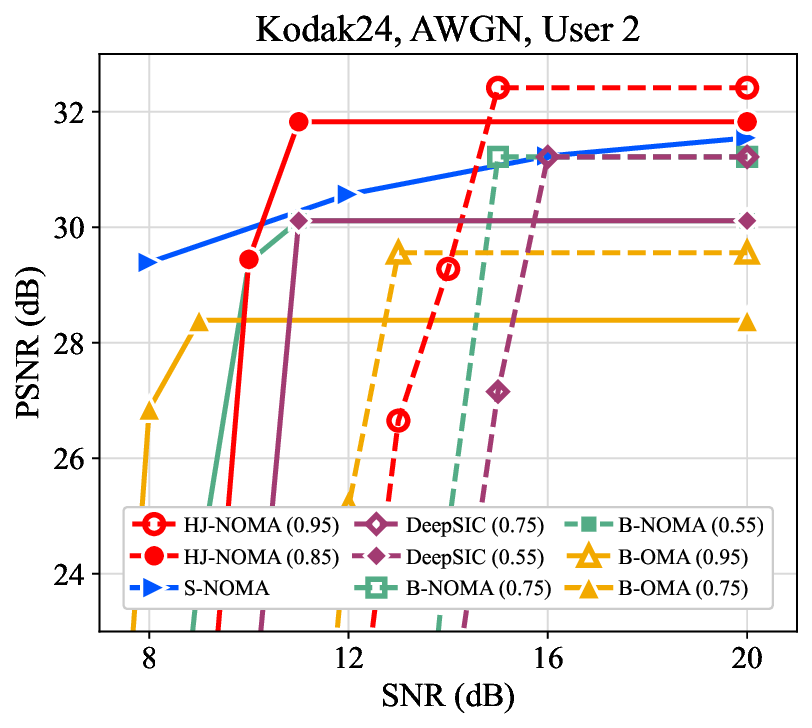}
		}
	\end{minipage}
	\begin{minipage}[htbp]{0.24\linewidth}
		\centering
		\subfloat[]{
			\label{fig:snr_user1_clic_awgn}
			\centering
			\includegraphics[width=1\textwidth]{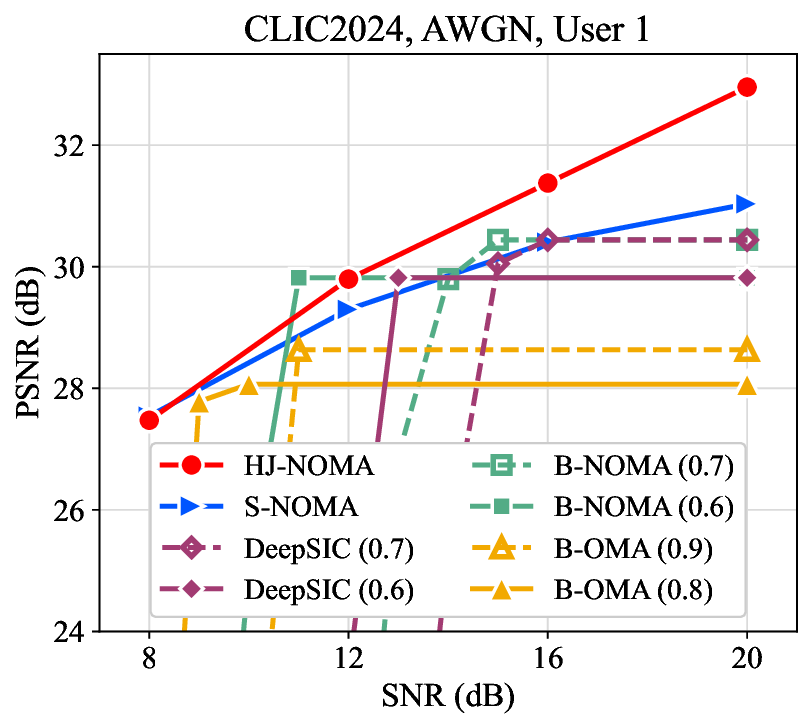}
		}
	\end{minipage}
	\begin{minipage}[htbp]{0.24\linewidth}
		\centering
		\subfloat[]{
			\label{fig:snr_user2_clic_awgn}
			\centering
			\includegraphics[width=1\textwidth]{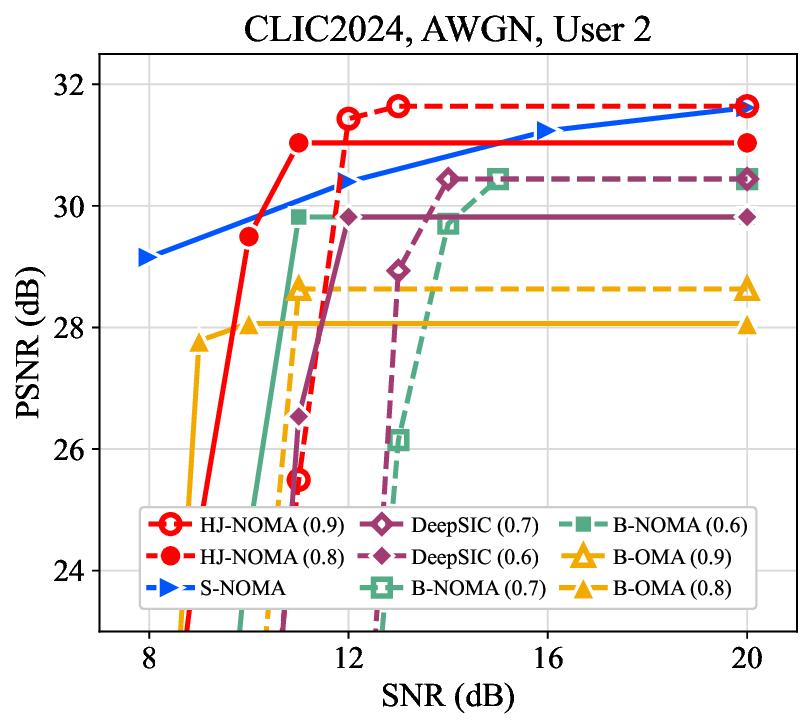}
		}
	\end{minipage}
	\begin{minipage}[htbp]{0.24\linewidth}
		\centering
		\subfloat[]{
            \label{fig:cbr_user1_kodak_awgn}
			\centering
			\includegraphics[width=1\textwidth]{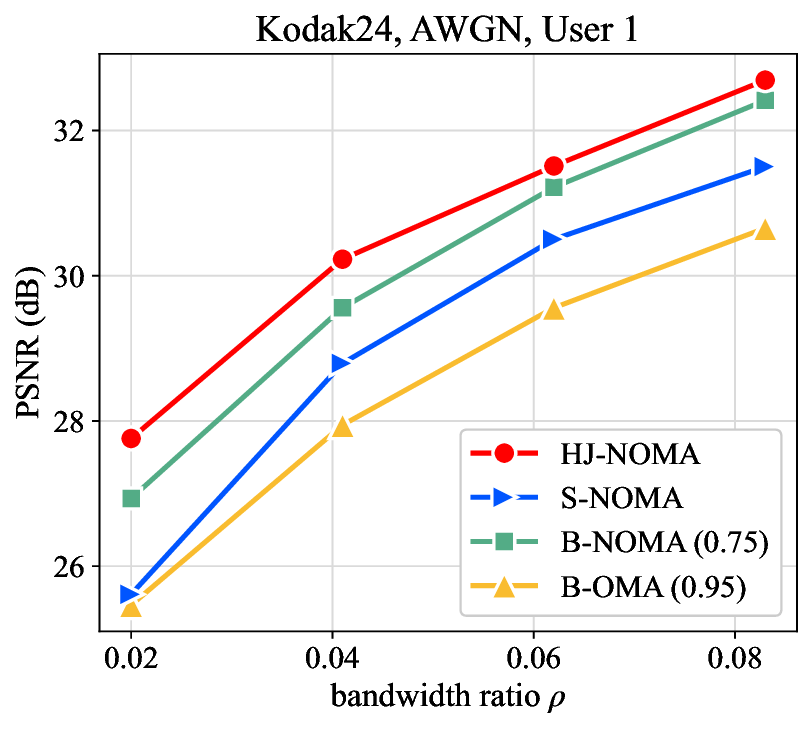}
		}
	\end{minipage}
	\begin{minipage}[htbp]{0.24\linewidth}
		\centering
		\subfloat[]{
            \label{fig:cbr_user2_kodak_awgn}
			\centering
			\includegraphics[width=1\textwidth]{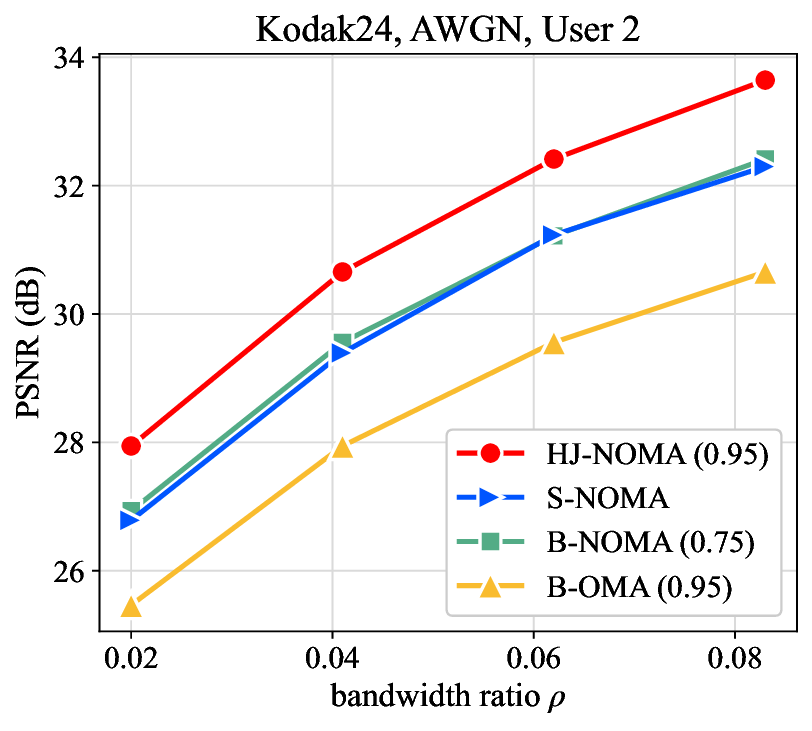}
		}
	\end{minipage}
	\begin{minipage}[htbp]{0.24\linewidth}
		\centering
		\subfloat[]{
            \label{fig:cbr_user1_clic_awgn}
			\centering
			\includegraphics[width=1\textwidth]{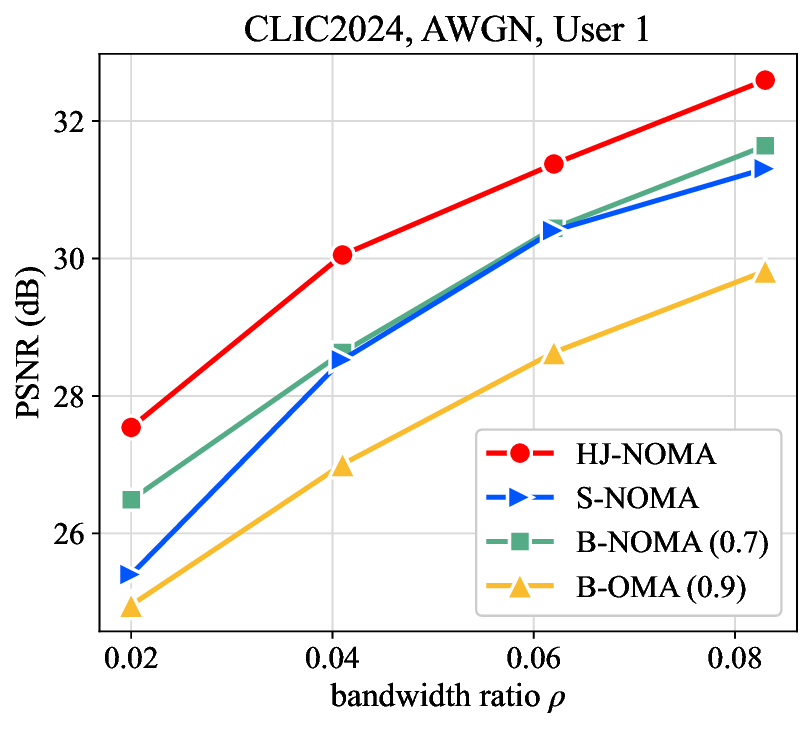}
		}
	\end{minipage}
	\begin{minipage}[htbp]{0.24\linewidth}
		\centering
		\subfloat[]{
            \label{fig:cbr_user2_clic_awgn}
			\centering
			\includegraphics[width=1\textwidth]{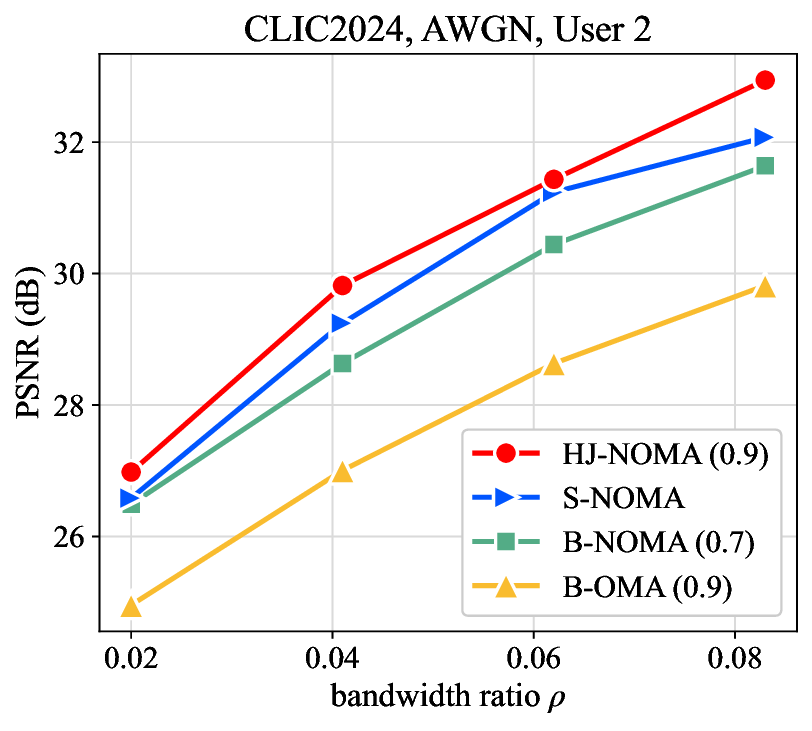}
		}
	\end{minipage}
	\caption{Reconstruction performance of HJ-NOMA and homogeneous baselines under AWGN-MAC. (a)-(d) PSNR versus SNR, where $\rho=1/16$. (e)-(h) PSNR versus $\rho$, where SNR = 16 dB. In HJ-NOMA, User 1 refers to SU and User 2 refers to BU.}
	\label{fig:psnr-awgn}
\end{figure*}
We compare HJ-NOMA with various homogeneous and heterogeneous multiple access baselines.

\begin{itemize}
\item \textbf{S-NOMA~\cite{10279499}.} A DL-based distributed JSCC framework that supports the uplink transmission of two SUs. The BS leverages a single decoder to decode and recover two users' transmitted images from the received superposed signal. Under the Rayleigh-MAC scenario, we concatenate two SUs' accurate CSI information with the received superposed signal and feed them into the semantic decoder.
\item \textbf{DeepSIC~\cite{9242305}}. A DL-based iterative interference cancellation scheme for two BUs, where user-specific classifiers iteratively refine the modulation symbol posteriors. The estimated posteriors are converted into bit LLRs for channel decoding.
\item \textbf{B-NOMA.} It incorporates two BUs to perform power-domain NOMA and applies SIC for signal detection. Specifically, we compare $P_1\Vert \boldsymbol{h}_1\Vert_2^2$ with $P_2\Vert \boldsymbol{h}_2\Vert_2^2$ and the signal corresponding to the larger value is decoded first, which is then subtracted from the superposed signal to decode the signal of the other user. The decoding process is presented in Fig.~\ref{fig:baseline_diagram}(a).
\item \textbf{H-NOMA.} It incorporates one SU and one BU to perform heterogeneous power-domain NOMA and employs conventional SIC for signal detection. Its detection procedure is similar to that of B-NOMA, except that the higher-power BU is decoded first.
\item \textbf{B-OMA.} The orthogonal transmission of two BUs, which is depicted in Fig.~\ref{fig:baseline_diagram}(b). This method eliminates the inter-user interference by dividing the orthogonal radio resources. The total $k$ channel uses are split by two users, each occupying $k/2$ channel uses.
\item \textbf{H-OMA.} The orthogonal transmission of one SU and one BU, where the total $k$ channel uses are equally divided between them. We further consider H-OMA-2x as an interference-free upper bound, where each user occupies $k$ channel uses, resulting in $2k$ total channel uses.
\end{itemize}
The maximum power allowed for each user is set as $P_{\text{max}}=1$. We adopt fixed power operating points, where $P_1=\omega P_{\text{max}}$ and $P_2=(1-\omega)P_{\text{max}}$, with $\omega\in[0, 1]$ denoting the power allocation factor. This satisfies the individual power constraints. Unless otherwise specified, we set $\omega=0.3$ for AWGN-MAC and $\omega=0.2$ for Rayleigh-MAC. In the following experiment results, User 1 and User 2 of all the heterogeneous schemes refer to SU and BU, respectively. To ensure fairness, all the BUs in the baselines adopt the exact same transmission pipeline (VVC+LDPC+4QAM) as that in HJ-NOMA.

\subsection{Performance Comparison with Homogeneous Baselines under AWGN-MAC}
We choose the widely adopted peak signal-to-noise (PSNR) to evaluate the reconstructed image. Fig.~\ref{fig:psnr-awgn} shows the performance of two users against SNRs under AWGN channels on two datasets\footnote{The number in the parentheses denotes the LDPC code rate of BU.}. In general, by circumventing the error propagation in conventional SIC and exploiting the performance upper bound of BitCom, our HJ-NOMA obtains a superior performance for both users. Figs.~\ref{fig:psnr-awgn}\subref{fig:snr_user1_kodak_awgn} and~\subref{fig:snr_user2_kodak_awgn} show that all the BUs exhibit the "cliff effect" in AWGN channels. While B-NOMA achieves better PSNR than B-OMA at high SNRs, it fails earlier as the channel condition deteriorates. Although DeepSIC replaces conventional SIC with AI-based MUD, it still presents the cliff effect since it relies on conventional bit-level transmission. Besides, it does not provide a consistent PSNR gain over B-NOMA. This is because conventional SIC already exploits an accurate linear channel model, whereas DeepSIC learns an approximate detection mapping. In contrast, HJ-NOMA leverages the robust transmission nature of SemCom for User 1, outperforming all bit-oriented methods over a wide SNR range. As for User 2, HJ-NOMA obtains a substantial gain over B-NOMA across the entire SNR regime. In Fig.~\ref{fig:psnr-awgn}\subref{fig:snr_user2_kodak_awgn}, despite operating at a higher channel coding rate (0.85) than B-NOMA (0.75), the BU in HJ-NOMA delays the initial cliff effect point to a significantly lower SNR (from 15 dB to 11 dB). This is attributed to the proposed detector that generates an accurate symbol posterior estimation and LLR mapping to facilitate LDPC decoding.

Meanwhile, HJ-NOMA achieves a comparable PSNR to S-NOMA for User 1 in the low-SNR regime while substantially widening the performance gap as the SNR increases, with a maximum PSNR gain of 1.9~dB obtained at SNR = 20 dB. This is attributed to the proposed consistency loss $\mathcal{L}_{\text{con}}$ that exploits the interplay between the superposed semantic and digital streams, thereby regularizing the detector to achieve superior performance. For User 2, HJ-NOMA (0.85) outperforms S-NOMA over a broad SNR interval. This indicates that HJ-NOMA fully unleashes the performance upper bound of BitCom in the heterogeneous uplink NOMA scenario, owing to our proposed HSAM for symbol-aligned restoration. Fig.~\ref{fig:psnr-awgn}\subref{fig:snr_user1_clic_awgn} and~\subref{fig:snr_user2_clic_awgn} show that the results on CLIC2024 are consistent with Kodak24, confirming the generalizability of HJ-NOMA.

Then we compare the rate-distortion performance of each method. As depicted in Fig.~\ref{fig:psnr-awgn}~\subref{fig:cbr_user1_kodak_awgn}-\subref{fig:cbr_user2_clic_awgn}, HJ-NOMA achieves the best performance across the entire bandwidth region for both users, datasets, and MAC types. Specifically, all NOMA-based methods consistently outperform B-OMA, indicating that NOMA utilizes spectrum resources more efficiently via non-orthogonal transmission. For User 1, B-NOMA shows a higher PSNR than S-NOMA. This is because the sufficient channel capacity of User 2 prevents the error propagation to User 1, whereas User 1 of S-NOMA still suffers from the heavy interference from User 2. However, the elimination of error propagation in B-NOMA comes at the cost of sacrificing the coding quality of User 2, which restricts its PSNR. Therefore, S-NOMA outperforms B-NOMA for User 2. As shown in Fig.~\ref{fig:psnr-awgn}\subref{fig:cbr_user1_kodak_awgn}, the PSNR gain of our HJ-NOMA over B-NOMA for User 1 grows as $\rho$ decreases. This stems from the efficient semantic feature extraction of SU rather than pixel-level encoding of BU, which leads to a better performance in bandwidth-constrained scenarios. Meanwhile, compared with S-NOMA, our heterogeneous framework benefits from a better inter-user signal diversity, which facilitates our detector in disentangling the superposition signal.

\subsection{Performance Comparison with Homogeneous Baselines under Rayleigh-MAC}
\begin{figure*}[tbp]
	\centering
\begin{minipage}[htbp]{0.24\linewidth}
	\centering
	\subfloat[]{
		\label{fig:snr_user1_kodak_slowfading}
		\centering
		\includegraphics[width=1\textwidth]{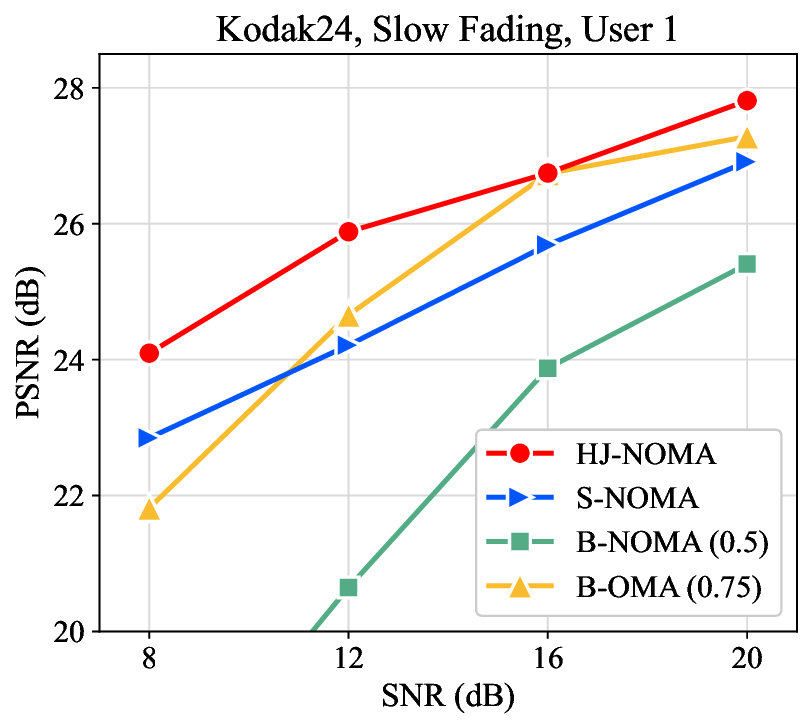}
	}
\end{minipage}
\begin{minipage}[htbp]{0.24\linewidth}
	\centering
	\subfloat[]{
		\label{fig:snr_user2_kodak_slowfading}
		\centering
		\includegraphics[width=1\textwidth]{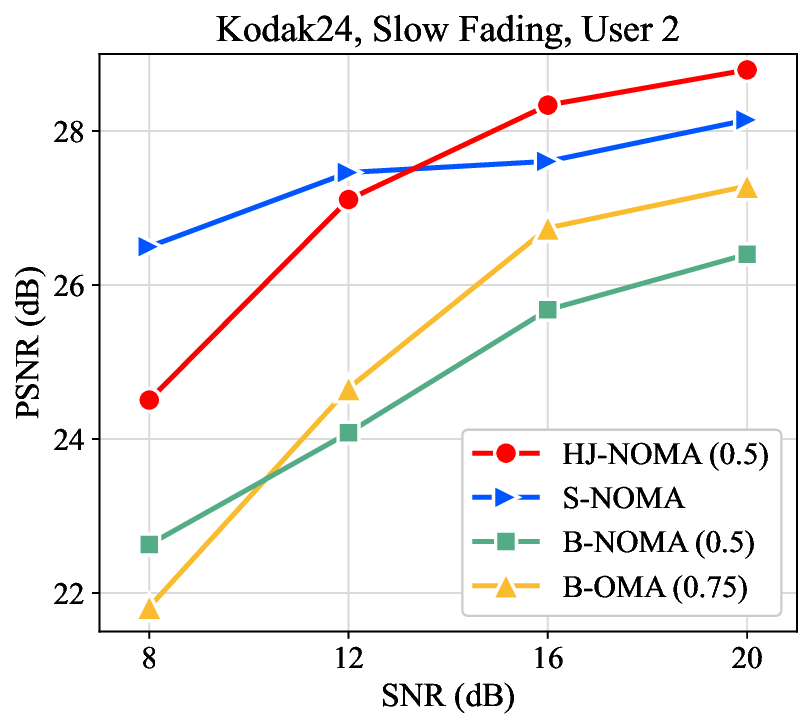}
	}
\end{minipage}	
\begin{minipage}[htbp]{0.24\linewidth}
	\centering
	\subfloat[]{
		\label{fig:cbr_user1_kodak_slowfading}
		\centering
		\includegraphics[width=1\textwidth]{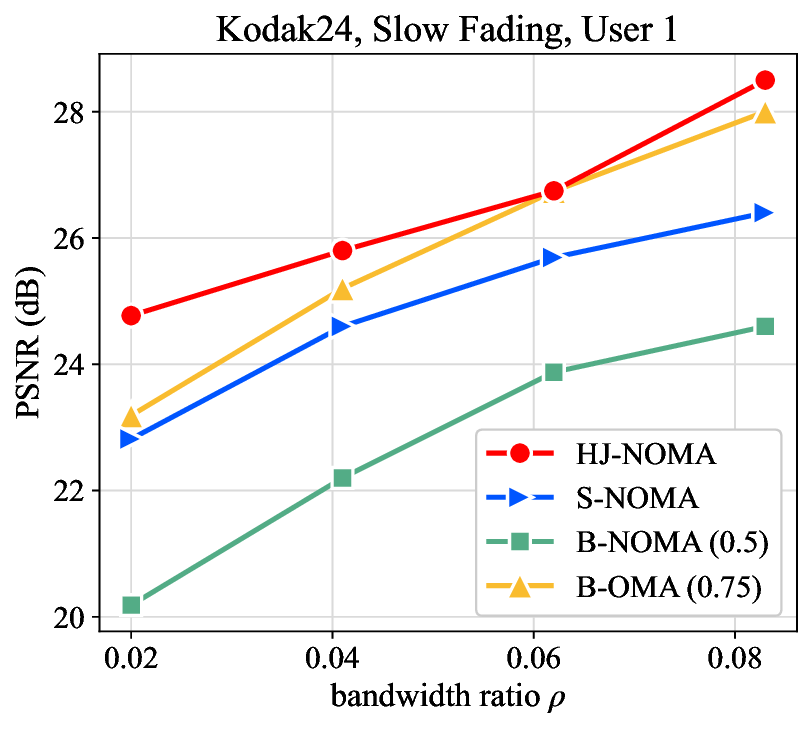}
	}
\end{minipage}
\begin{minipage}[htbp]{0.24\linewidth}
	\centering
	\subfloat[]{
		\label{fig:cbr_user2_kodak_slowfading}
		\centering
		\includegraphics[width=1\textwidth]{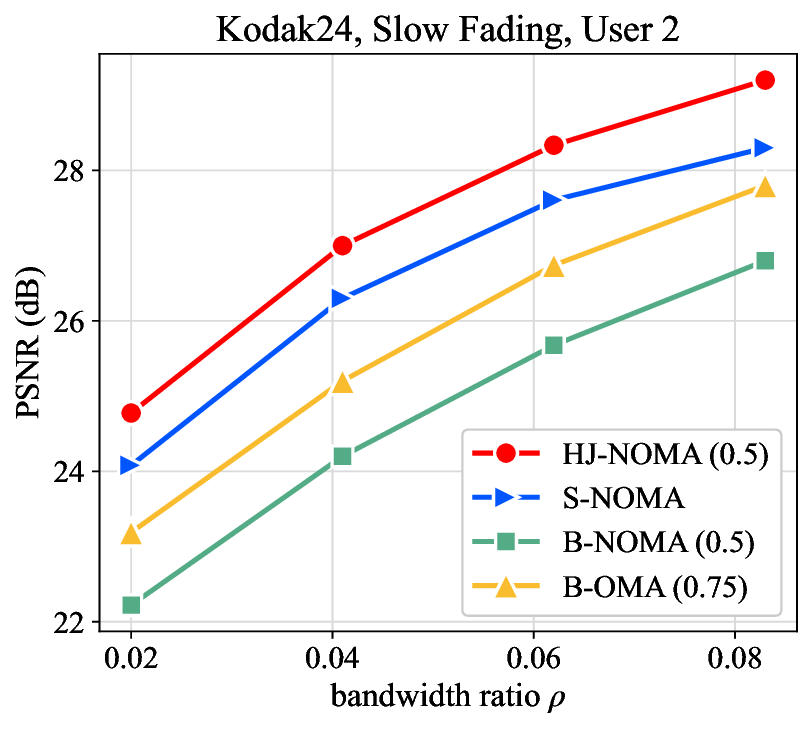}
	}
\end{minipage}	
	\caption{Reconstruction performance of HJ-NOMA and homogeneous baselines under slow fading Rayleigh-MAC with perfect CSI. (a)-(b) PSNR versus SNR, where $\rho=1/16$. (c)-(d) PSNR versus $\rho$, where SNR = 16 dB. In HJ-NOMA, User 1 refers to SU and User 2 refers to BU.}
\label{fig:psnr-slowfading}
\end{figure*}

\begin{figure*}[tbp]
	\centering
\begin{minipage}[htbp]{0.295\linewidth}
	\centering
	\subfloat[]{
		\label{fig:csivar_user1_kodak_slowfading}
		\centering
		\includegraphics[width=1\textwidth]{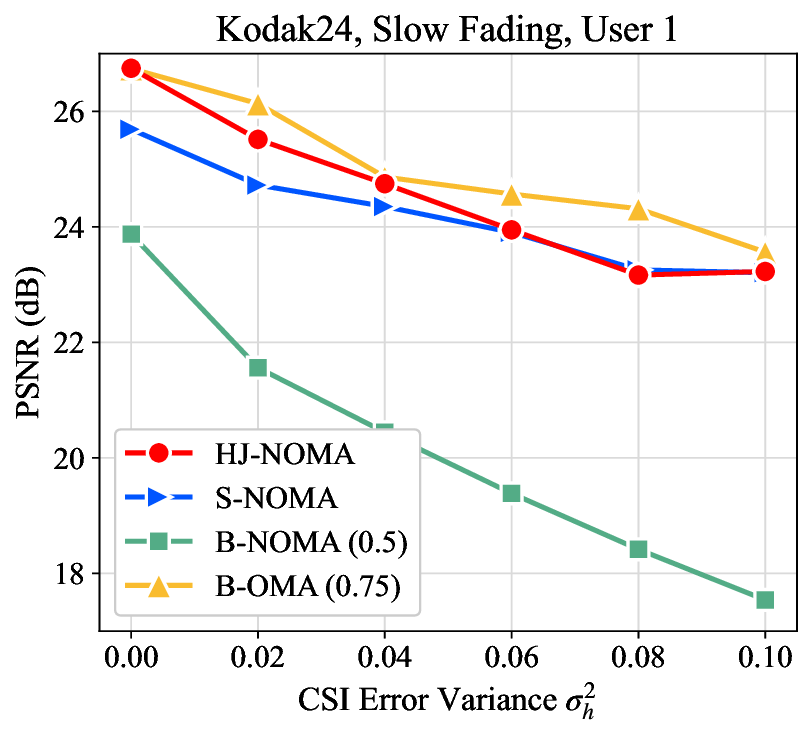}
	}
\end{minipage}
\begin{minipage}[htbp]{0.295\linewidth}
	\centering
	\subfloat[]{
		\label{fig:csivar_user2_kodak_slowfading}
		\centering
		\includegraphics[width=1\textwidth]{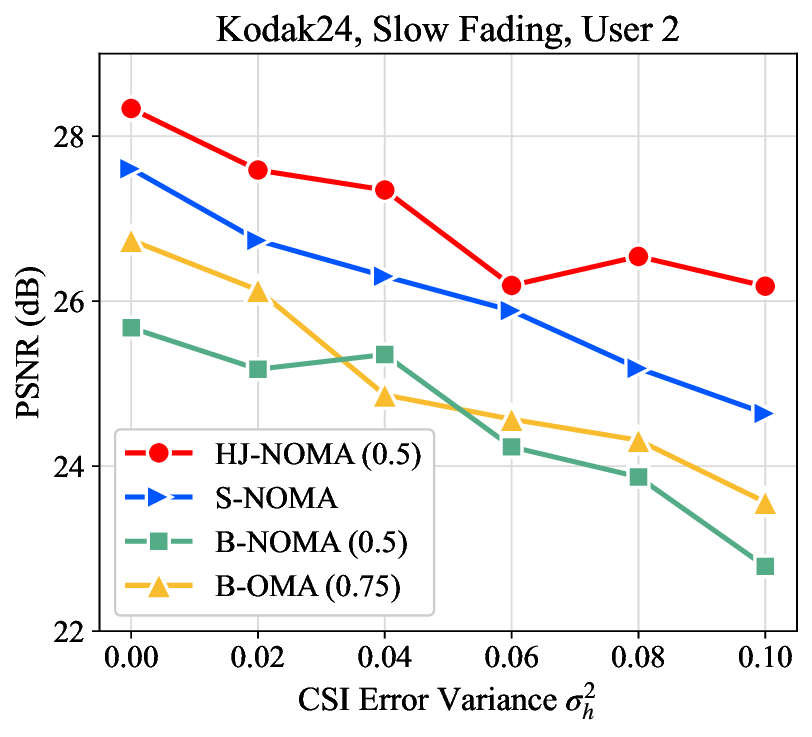}
	}
\end{minipage}	
\begin{minipage}[htbp]{0.295\linewidth}
	\centering
	\subfloat[]{
		\label{fig:csivar_avg_kodak_slowfading}
		\centering
		\includegraphics[width=1\textwidth]{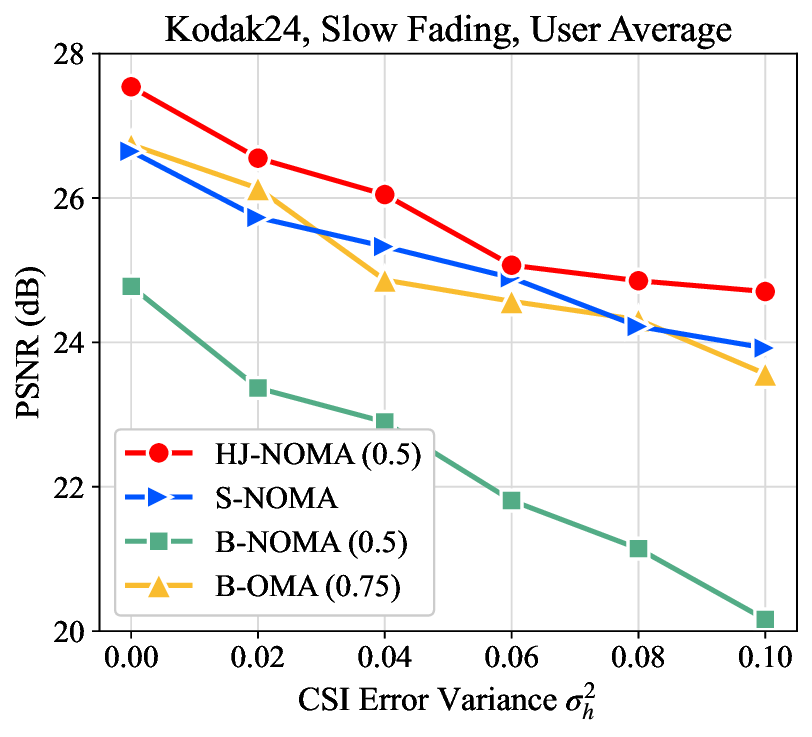}
	}
\end{minipage}	
	\caption{Reconstruction performance of HJ-NOMA and homogeneous baselines under slow fading Rayleigh-MAC with CSI estimation errors, where $\rho=1/16$ and SNR = 16 dB.}
\label{fig:psnr-slowfading-csivar}
\end{figure*}

\begin{figure}[tbp]
	\centering
\begin{minipage}[htbp]{0.48\linewidth}
	\centering
	\subfloat[]{
		\label{fig:snr_user1_kodak_blockfading}
		\centering
		\includegraphics[width=1\textwidth]{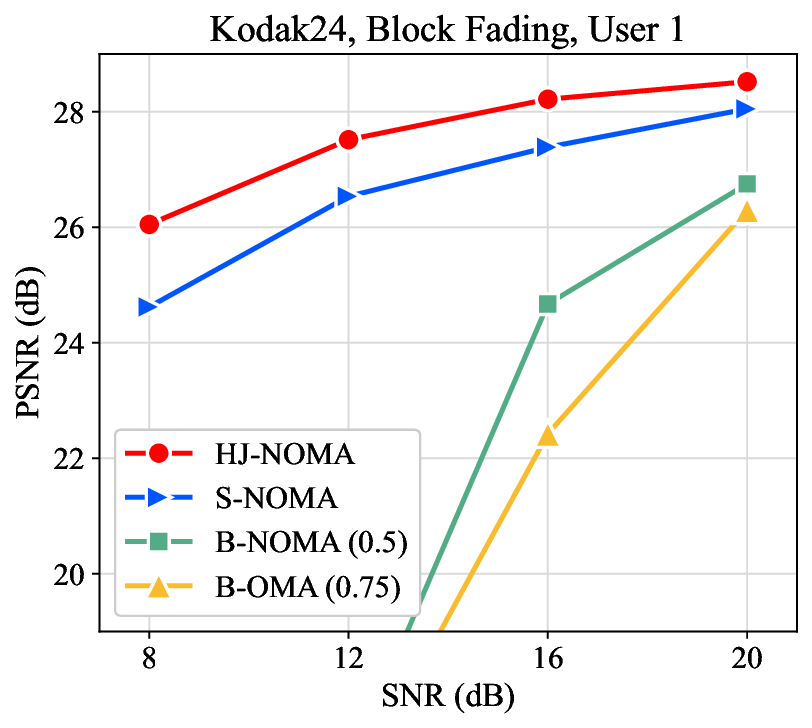}
	}
\end{minipage}
\begin{minipage}[htbp]{0.48\linewidth}
	\centering
	\subfloat[]{
		\label{fig:snr_user2_kodak_blockfading}
		\centering
		\includegraphics[width=1\textwidth]{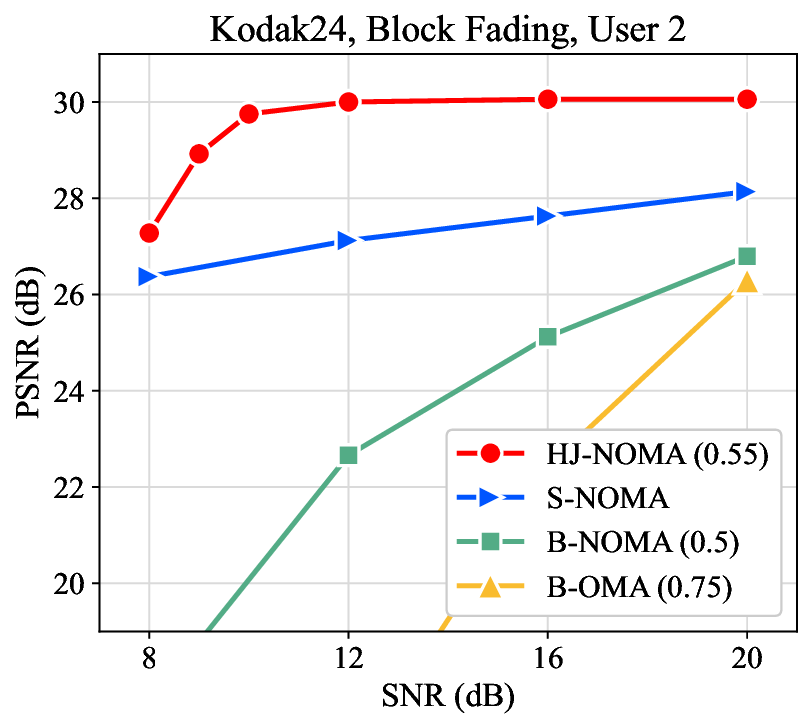}
	}
\end{minipage}	
	\caption{Reconstruction performance of HJ-NOMA and homogeneous baselines under block fading Rayleigh-MAC with perfect CSI, where $\rho=1/16$.}
\label{fig:psnr-blockfading}
\end{figure}

This subsection investigates our framework and homogeneous baselines under various fading channels. We first consider the slow fading Rayleigh-MAC, where the channel coefficients remain unchanged for each transmitted image. The results are shown in Fig.~\ref{fig:psnr-slowfading}. Our HJ-NOMA consistently achieves the best PSNR for User 1, exhibiting competitive performance due to the proposed CSI conditioning module. As for User 2, Fig.~\ref{fig:psnr-slowfading}\subref{fig:snr_user2_kodak_slowfading} illustrates that HJ-NOMA outperforms all the BU baselines across the entire SNR region. At low SNR, our BU undergoes performance degradation compared to S-NOMA due to the increased outage probability under deep fading, where instantaneous SNR may fall below the LDPC decoding threshold. In contrast, S-NOMA benefits from the resilience of SemCom. However, as SNR increases, User 2 of S-NOMA saturates and is eventually surpassed by the BU of our HJ-NOMA. This shows that with our CSI-aware detection backbone, the upper bound of BU can be unlocked in fading scenarios as well. From Fig.~\ref{fig:psnr-slowfading}\subref{fig:cbr_user1_kodak_slowfading} and~\subref{fig:cbr_user2_kodak_slowfading} we can observe that HJ-NOMA outperforms other baselines under different bandwidth constraints.

In practical wireless systems, the BS may obtain imperfect CSI, while the channel coefficients may vary within one transmission. We further study the impact of imperfect CSI on each method under slow fading channels, where the residual errors of channel estimation are modeled as $\Delta \boldsymbol{h} \sim \mathcal{CN}(0, \sigma_h^2\mathbf{I}_k)$. Fig.~\ref{fig:psnr-slowfading-csivar} plots the PSNRs of User 1 and User 2, along with the average PSNR across the two users, versus the CSI error variance $\sigma_h^2$. Note that HJ-NOMA and S-NOMA were trained with only perfect CSI and directly evaluated using imperfect CSI. It can be observed that HJ-NOMA achieves the highest average PSNR and User 2 PSNR over the entire range of $\sigma_h^2$, which demonstrates its zero-shot robustness to CSI errors. For User 1, HJ-NOMA remains comparable to S-NOMA and surpasses it at small CSI-error variances, while B-OMA performs the best when $\sigma_h^2\ne 0$. This is because the weak user of NOMA is sensitive to CSI accuracy, whereas orthogonal scheme avoids the combined impact of CSI mismatch and multi-user interference. Since the current training adopts perfect CSI, fine-tuning HJ-NOMA with imperfect CSI may further improve its performance.

Then, we compare the performance of different methods under block fading Rayleigh channels, where the fading blocklength matches the LDPC blocklength. Here, we apply random interleavers to all the BUs in the compared methods. Fig.~\ref{fig:psnr-blockfading} shows that HJ-NOMA achieves the highest PSNR for both users across the entire SNR regime. For User 1, the performance gap between HJ-NOMA and S-NOMA widens with decreasing SNR, with a 1.45 dB PSNR gain achieved at SNR = 8 dB. For User 2, our method approaches the performance ceiling when SNR $>$ 12 dB and begins to decrease between 9 and 8 dB. In comparison, B-NOMA and B-OMA exhibit earlier cliff effects. The result verifies the effectiveness of our proposed CSI-aware detection mechanism in a time-varying fading environment.

\subsection{Performance Comparison with Homogeneous Baselines against Various Power Allocation Strategies}
\begin{figure*}[tbp]
	\centering
	\begin{minipage}[htbp]{0.49\linewidth}
		\centering
		\subfloat[PSNR curves of User 1 and User 2 versus $\omega$.]{
			\label{fig:psnr_omega}
			\centering
			\includegraphics[width=1\textwidth]{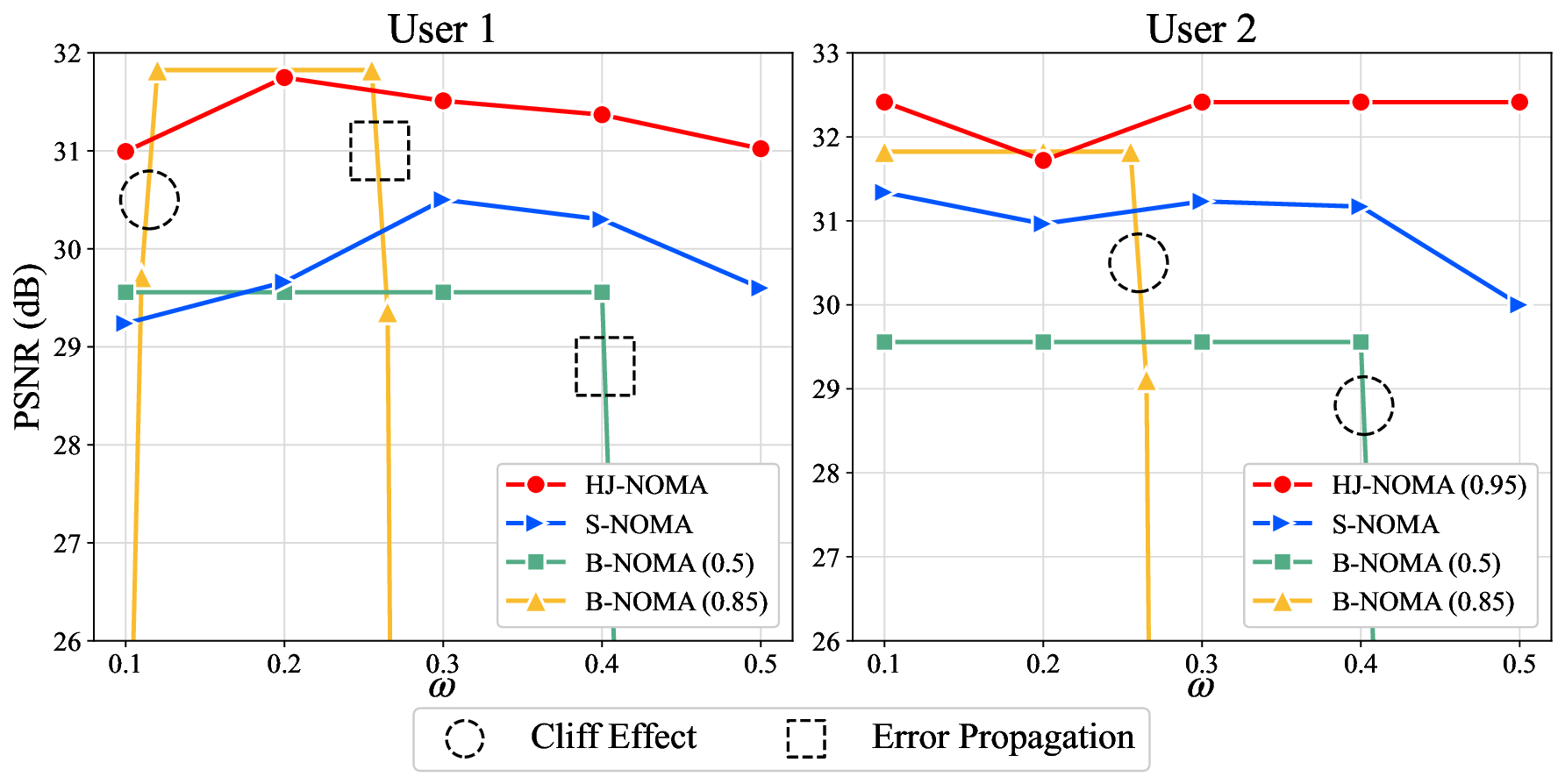}
		}
	\end{minipage}	
	\begin{minipage}[htbp]{0.49\linewidth}
		\centering
		\subfloat[PSNR bar charts of two users when $\omega=0.1$ and $\omega=0.5$.]{
			\label{fig:psnr_tradeoff_kodak}
			\centering
			\includegraphics[width=1\textwidth]{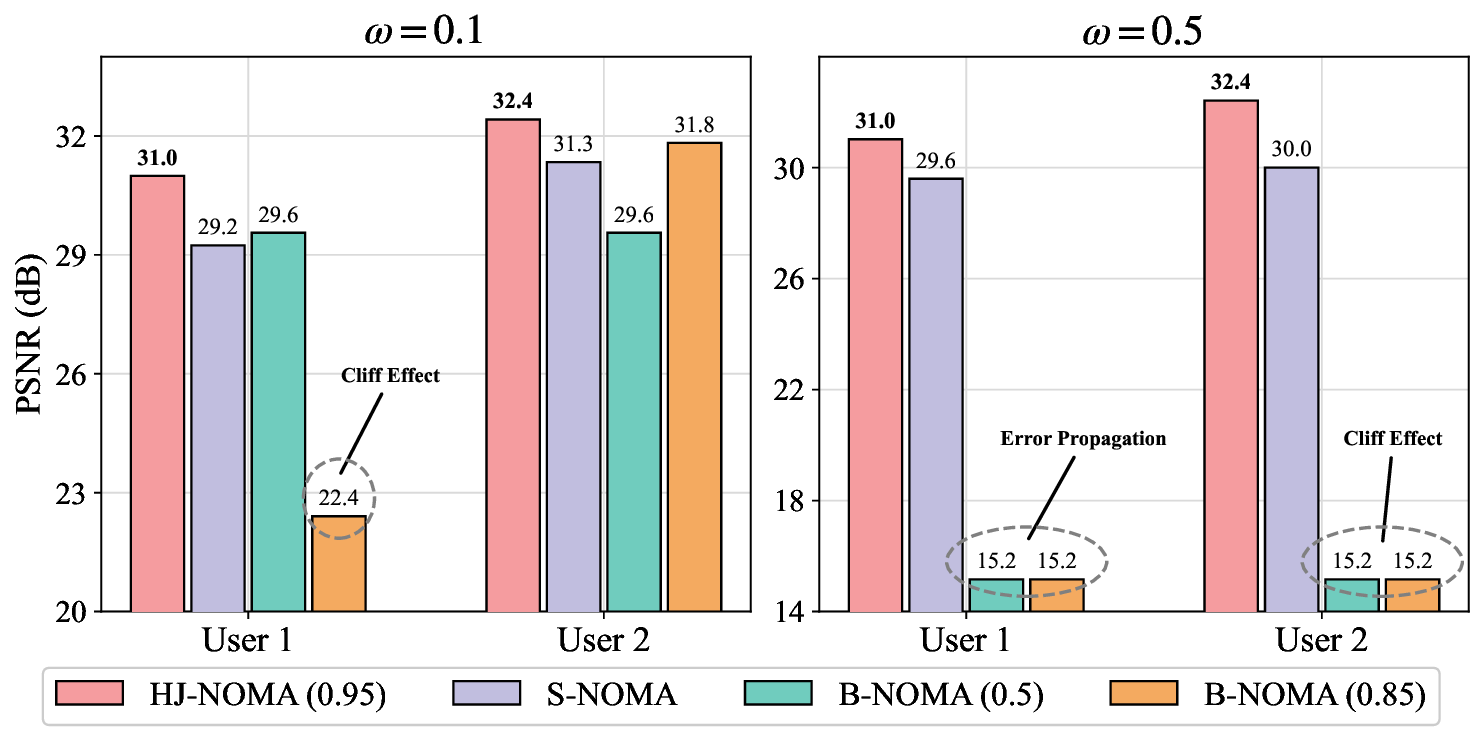}
		}
	\end{minipage}	
	\caption{Reconstruction performance of HJ-NOMA and other homogeneous NOMA-based baselines on Kodak24 dataset with varying power allocation factors $\omega$. SNR = 16 dB and $\rho=1/16$. In HJ-NOMA, User 1 refers to SU and User 2 refers to BU.}
	\label{fig:psnr-power_ratio}
\end{figure*}

\begin{figure}[tbp]
	\centering
\begin{minipage}[htbp]{0.49\linewidth}
	\centering
	\subfloat[]{
		\label{snr_user1_kodak_awgn_hete}
		\centering
		\includegraphics[width=1\textwidth]{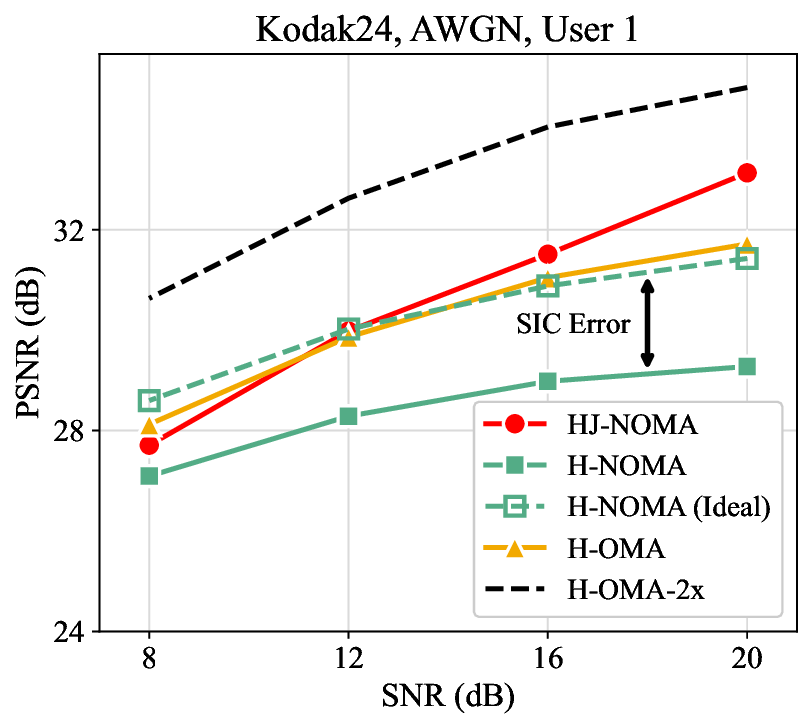}
	}
\end{minipage}
\begin{minipage}[htbp]{0.49\linewidth}
	\centering
	\subfloat[]{
		\label{snr_user2_kodak_awgn_hete}
		\centering
		\includegraphics[width=1\textwidth]{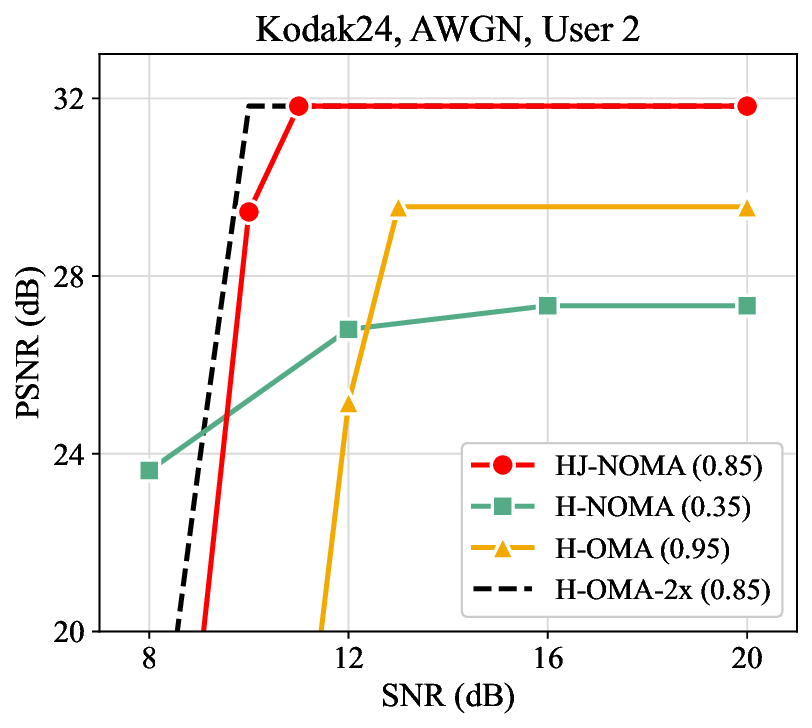}
	}
\end{minipage}	
	\caption{Reconstruction performance of HJ-NOMA and heterogeneous baselines under AWGN-MAC, where $\rho=1/16$. User 1 refers to SU and User 2 refers to BU.}
\label{fig:psnr-heterogeneous}
\end{figure}

Furthermore, we investigate the impact of the power allocation factor $\omega$ on the performance of NOMA systems. Since BU typically demands more stringent data recovery than SU, the system tends to allocate the major power budget to BU. Hence, we explore the performance for $\omega\in[0.1, 0.5]$. As shown in Fig.~\ref{fig:psnr-power_ratio}\subref{fig:psnr_omega}, the PSNRs of both HJ-NOMA and S-NOMA remain consistently above 29~dB, which demonstrates their insensitivity to power changes. The PSNRs of their User 1 exhibit a non-monotonic trend with respect to $\omega$. This reveals the trade-off between signal power and signal separability in NOMA systems. Increasing $\omega$ raises the power of User 1 but narrows the power disparity between the two users, which degrades the performance when two signal powers become comparable. Nevertheless, our HJ-NOMA still outperforms S-NOMA and maintains robustness when $\omega$ approaches $0.5$. This is attributed to our end-to-end fine-tuning stage, where the encoded semantic features are adapted to the distribution of BU's symbols to mitigate the inter-user interference.

In contrast, B-NOMA is more vulnerable to $\omega$. The PSNR of User 2 in B-NOMA drops drastically as $\omega$ exceeds a certain threshold, namely "cliff effect". This is because increasing $\omega$ imposes a two-fold penalty on User 2: a reduction in its own power and a simultaneous surge in interference from User 1. Meanwhile, User 1 in B-NOMA suffers from not only the cliff effect but also error propagation. For B-NOMA (0.85), the transmission fails at $\omega=0.1$ due to User 1's own limited power. When $\omega\in[0.12, 0.25]$, User 1 is allocated with sufficient power while no decoding errors occur in User 2, which guarantees its error-free performance. Once $\omega>0.26$, the BS cannot correctly decode the signal of User 2, whose bit errors pass to User 1 through SIC and immediately trigger the performance breakdown. Reducing the LDPC rate to 0.5 extends B-NOMA's feasible region but still fails at $\omega=0.4$. Conversely, HJ-NOMA successfully operates at $\omega=0.5$ even with a 0.95 LDPC rate. This demonstrates the superior resilience of HJ-NOMA in various power allocation scenarios.

To clearly reveal the overwhelming advantage of HJ-NOMA, we present the direct PSNR comparison of different methods with fixed $\omega$ values in Fig.~\ref{fig:psnr-power_ratio}\subref{fig:psnr_tradeoff_kodak}. It is shown that regardless of whether the user power levels are highly distinguishable (0.1) or strictly equal (0.5), HJ-NOMA consistently maintains optimal joint detection performance, verifying its strong robustness. In contrast, B-NOMA completely fails under the equal power condition since it lacks power disparity for carrying out SIC. While S-NOMA also exhibits great resilience, it remains strictly suboptimal compared to our method, which verifies the superiority of our heterogeneous joint detection mechanism over pure semantic approaches.

\subsection{Performance Comparison with Heterogeneous Baselines}
\begin{figure*}[tbp]
	\centering
\begin{minipage}[htbp]{0.49\linewidth}
	\centering
	\subfloat[PSNR gain of HJ-NOMA over S-NOMA in zero-shot setting.]{
		\label{gain-heatmap}
		\centering
		\includegraphics[width=1\textwidth]{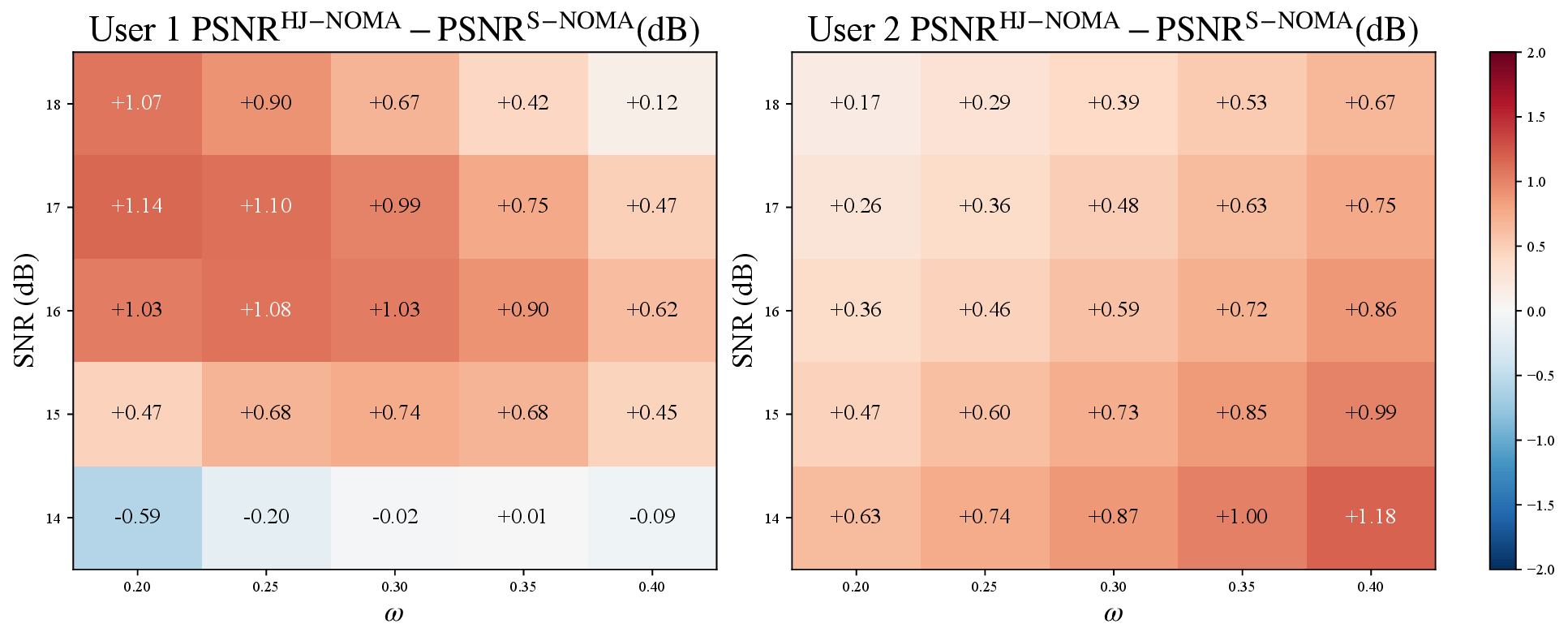}
	}
\end{minipage}
\begin{minipage}[htbp]{0.46\linewidth}
	\centering
	\subfloat[Comparison of zero-shot model with single-point optimal model.]{
		\label{3d}
		\centering
		\includegraphics[width=1\textwidth]{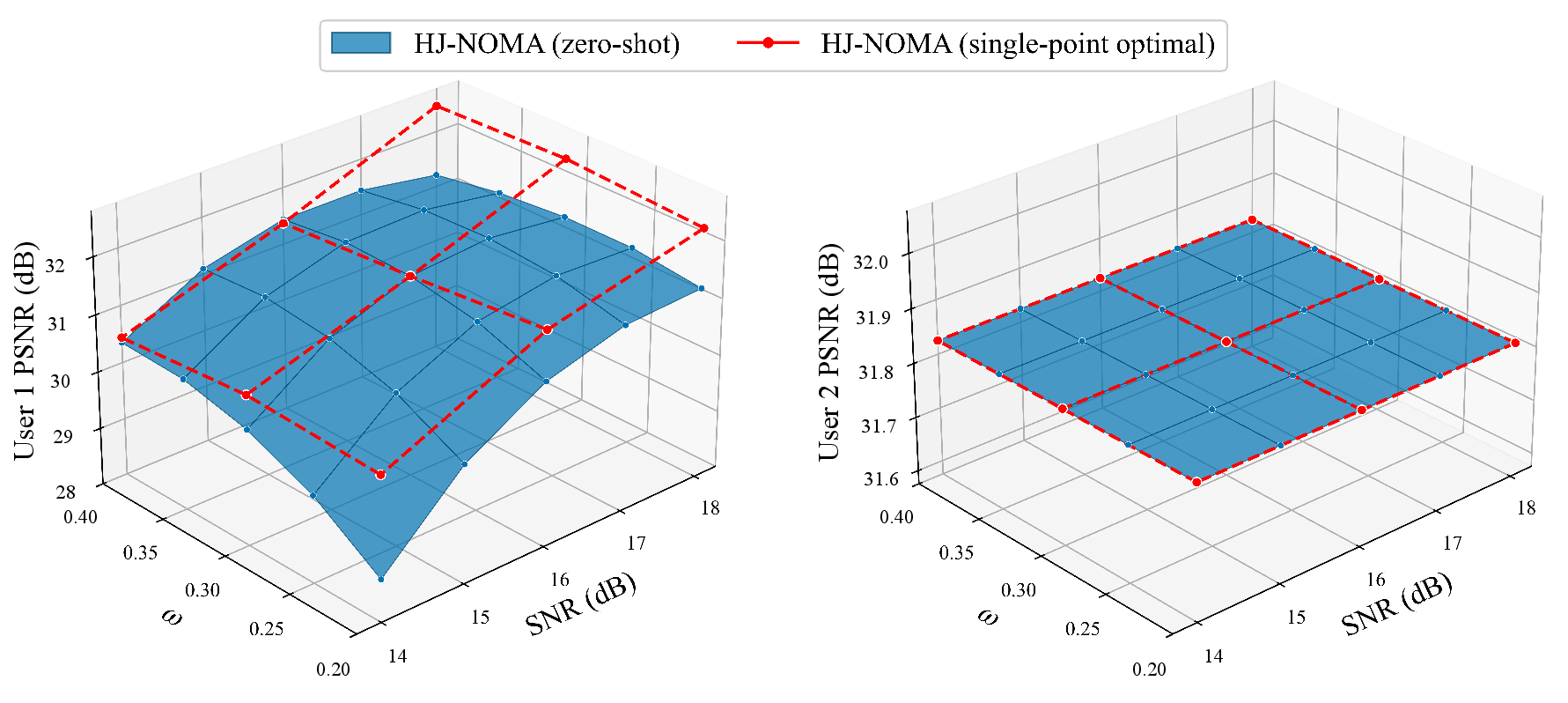}
	}
\end{minipage}	
	\caption{Cross-condition generalization of HJ-NOMA in terms of SNR and allocated power $\omega$ under AWGN-MAC with $\rho=1/16$. The training is fixed at SNR = 16 dB and $\omega=0.3$.}
\label{fig:zeroshot}
\end{figure*}
\begin{table}[tbp]
	\renewcommand\arraystretch{0.95}
    \setlength{\tabcolsep}{3pt}
	\begin{center}
		\caption{Transmission quality and convergence speed of different symbol alignment modules, where SNR = 16 dB and LDPC code rate is 0.95. Epochs: epochs to reach target SU PSNR (25 dB) on validation set. \label{Tab1}}
		\begin{tabular}{c|cccc}
			\toprule
			\multirow{2}{*}{Architecture} & SU PSNR & BU PSNR & BU BER & Epochs \\
            &(dB) $\uparrow$&(dB) $\uparrow$&$\downarrow$&$\downarrow$\\
			\midrule
			No HSAM & 31.00 & 32.29 & $10^{-6}$& 684 \\
                HSAM-shared & 31.61$(\re{\uparrow 0.61})$ & 15.16$(\realbl{\downarrow 17.13})$ & $10^{-1}$ $(\realbl{\uparrow})$& 609$(\re{\downarrow 75})$\\
                \midrule
			HSAM (\textbf{Ours}) & 31.53$(\re{\uparrow 0.53})$ & 32.38$(\re{\uparrow 0.09})$ & $10^{-7}$ $(\re{\downarrow})$& 261$(\re{\downarrow 423})$ \\	
			\bottomrule
		\end{tabular}
	\end{center}
     \vspace{-0.15cm}
\end{table}

We further compare HJ-NOMA with heterogeneous transmission schemes. To quantify SIC error propagation, we also include H-NOMA (Ideal) for User 1. It replaces the regenerated BU signal with the exact transmitted signal, enabling error-free interference cancellation before SU decoding. Hence, the PSNR gap between H-NOMA and H-NOMA (Ideal) reflects the SU performance loss caused by BU decoding and SIC errors. Fig.~\ref{fig:psnr-heterogeneous}\subref{snr_user1_kodak_awgn_hete} demonstrates this consistent gap of approximately 1.5-2.2 dB, which indicates that although semantic JSCC degrades gracefully under channel noise~\cite{djscc}, it cannot eliminate the BU symbol interference caused by SIC errors. At SNR = 8 dB, HJ-NOMA is slightly inferior to H-NOMA (Ideal) and H-OMA, since inter-user interference is eliminated through perfect cancellation in H-NOMA (Ideal) and orthogonal transmission in H-OMA. In contrast, HJ-NOMA is simultaneously affected by severe channel noise and interference. As the SNR increases, HJ-NOMA eventually surpasses both baselines. Meanwhile, H-OMA-2x remains above the other schemes as an interference-free upper bound.

The results of User 2 are shown in Fig.~\ref{fig:psnr-heterogeneous}\subref{snr_user2_kodak_awgn_hete}. HJ-NOMA maintains a PSNR of 31.82 dB for SNR $>$ 11 dB, whereas H-OMA-2x achieves the same PSNR for SNR $>$ 10 dB. Their "cliff effect" thresholds differ by only 1 dB. Therefore, HJ-NOMA approaches the upper bound in terms of the BU decoding threshold, while consistently outperforming H-OMA across the entire SNR range. H-NOMA (0.35) with a highly redundant LDPC still degrades as the SNR decreases, while increasing its LDPC rate to 0.5 yields only 22.07 dB for User 2 at SNR = 20 dB. This reflects the two-fold challenge of heterogeneous SIC: semantic interference impairs BU detection, whose errors then propagate to SU decoding. HJ-NOMA mitigates both effects through joint detection without SIC.

\subsection{Zero-Shot Generalization}
\label{subsec:zeroshot}
To evaluate the cross-condition generalization performance, we conduct a zero-shot experiment in terms of channel noise level and allocated power. Specifically, we select the models of HJ-NOMA and S-NOMA trained under $(\text{SNR}, \omega)=$(16 dB, 0.3) and directly test them over SNR $\in [14, 18]$ dB and $\omega \in [0.2, 0.4]$. The PSNR gain of HJ-NOMA over S-NOMA is illustrated in Fig.~\ref{fig:zeroshot}\subref{gain-heatmap}. HJ-NOMA improves the User 1 PSNR in 21 out of the 25 operating points. At SNR = 14 dB and low $\omega$, the fixed HJ-NOMA model becomes inferior to S-NOMA, which defines a boundary of the present zero-shot model. For User 2, HJ-NOMA provides consistent gains over the entire SNR-$\omega$ grid. Therefore, HJ-NOMA exhibits a relative advantage over S-NOMA under moderate SNR and power allocation variations around its training condition. Note that changes in channel type, bandwidth ratio, or modulation order require retraining the model.

Furthermore, the generalized zero-shot model is compared with multiple models which were specifically optimized for the target conditions, denoted as "single-point optimal". Fig.~\ref{fig:zeroshot}\subref{3d} shows that for User 1, the zero-shot HJ-NOMA exhibits graceful performance degradation as the test condition moves away from its training condition. Its minimum PSNR is 28.74 dB and obtained at $(\text{SNR}, \omega)=$(14 dB, 0.2), which has a 1.77 dB PSNR gap compared with the optimal model. For User 2, both settings yield 31.82 dB at all the operating points. This overlap results from error-free LDPC decoding, after which the reconstruction quality is determined by the VVC coding quality and thus the PSNR reaches saturation.

\subsection{Ablation Studies}
\label{subsec:ablation}

\begin{table}[t]
	\renewcommand\arraystretch{0.95}
    \setlength{\tabcolsep}{3pt}
    \begin{center}
    \caption{Ablation results of different training strategies on Kodak24 dataset with SNR = 20 dB and LDPC rate 0.95. Here we define $\bar{\lambda}_2=\lambda_2/\sigma_n^2$. Best results are highlighted in bold.}
    \label{tab:loss_stage_ablation}
    \begin{tabular}{cc|cccc}
        \toprule
        \multirow{2}{*}{Stage III} & \multirow{2}{*}{$\bar{\lambda}_2$} & SU PSNR & BU PSNR & BU Pre-LDPC & Decoded \\
        & & (dB) $\uparrow$ & (dB) $\uparrow$ & BLER $\downarrow$ & Images $\uparrow$ \\
        \midrule
        \xmark & 0.1/$\sigma_n^2$ (10) & 29.52 & 17.54 & 6.08$\times 10^{-1}$ & 3/24 \\
        \cmark & 0 & 33.12 & 31.69 & 4.02$\times 10^{-2}$ & 23/24 \\
        \cmark & 1 & 33.15 & \textbf{32.41} & 2.55$\times 10^{-2}$ & \textbf{24/24} \\
        \cmark & 5 & 33.17 & \textbf{32.41} & \textbf{2.11} $\times 10^{-2}$ & \textbf{24/24} \\
        \cmark & 0.1/$\sigma_n^2$ (10) & \textbf{33.24} & \textbf{32.41} & 3.33$\times 10^{-2}$ & \textbf{24/24} \\
        \bottomrule
    \end{tabular}
    \end{center}
    \vspace{-0.15cm}
\end{table}

In this subsection, we dive into several key components of HJ-NOMA to study their effects on the entire framework.
\subsubsection{Symbol Alignment Module}
We compare different variants of the symbol alignment module in our post-processor to verify the effectiveness of our proposed HSAM. To be specific, three architectures are considered:
\begin{itemize}
\item \textbf{No HSAM}. It does not use HSAM but directly applies a patch reverse merging block to output $\hat{\mathbf{Y}}_b$.
\item \textbf{HSAM-shared}. It adopts one shared patch reverse merging block and duplicates the output $C/2$ times, followed by a MLP to obtain $\hat{\mathbf{Y}}_b$.
\item \textbf{HSAM (Ours)}. It adopts $C/2$ independent patch reverse merging blocks, followed by a MLP to obtain $\hat{\mathbf{Y}}_b$. 
\end{itemize}

Table~\ref{Tab1} shows that HSAM improves the PSNRs of both users and reduces the BER to $10^{-7}$. Although HSAM-shared achieves a slightly higher SU PSNR, it severely compromises BU. This implies that a single shared block cannot distinguish the channel subspaces and extract the accurate temporal symbols for BU, thus restricting the network's capability in symbol probability estimation. It also verifies the necessity of designing $C/2$ independent blocks. Moreover, HSAM largely accelerates the training convergence, which attains the target validation PSNR using merely 43\% epochs required by others. In conclusion, HSAM balances the trade-off between high-fidelity semantic transmission and reliable digital communication while enhancing the training efficiency.

\subsubsection{Training Strategy}

We investigate the impact of Stage III fine-tuning and the physical consistency loss $\mathcal{L}_{\text{con}}$ in Table~\ref{tab:loss_stage_ablation}. We denote the effective coefficient of $\mathcal{L}_{\text{con}}$ by \(\bar{\lambda}_2=\lambda_2/\sigma_n^2\), whose default value is $0.1/\sigma_n^2$. The BU pre-LDPC BLER is measured before channel decoding. The number of decoded images indicates successful VVC reconstruction, since even a few residual bit errors may cause decoding failure. The results show that Stage III improves the SU PSNR by over 3 dB and substantially reduces the BU BLER, which verifies that end-to-end fine-tuning benefits both users.

Based on this, a sensitivity analysis is conducted on $\bar{\lambda}_2$. We found that removing \(\mathcal{L}_{\mathrm{con}}\) decreases the SU PSNR by 0.12 dB and the BU PSNR by 0.72 dB. Only 23 of the 24 BU images are successfully decoded without \(\mathcal{L}_{\mathrm{con}}\), whereas all positive-coefficient variants recover the complete test set. This validates the necessity of incorporating $\mathcal{L}_{\text{con}}$. 
The default $\bar{\lambda}_2$ yields the highest SU PSNR without BU decoding failure, although it does not achieve the lowest pre-LDPC BLER, revealing a mild trade-off between the two users' task performance.

\subsection{Visualizations}
\begin{figure*}[tbp]
    \centering
    \begin{minipage}[tbp]{0.06\linewidth}
        \centering
        \textbf{User 1}\\
        \vspace{3.3cm}
        \textbf{User 2}
    \end{minipage}
    \begin{minipage}[tbp]{0.182\linewidth}
        \centering
        \textbf{Original}
        \includegraphics[width=1\textwidth]{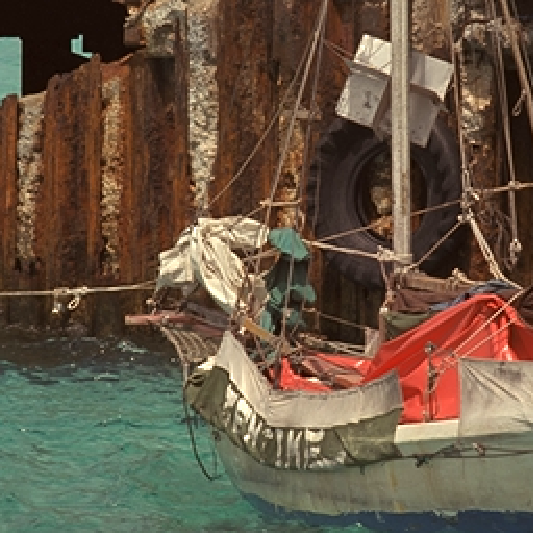}
        PSNR (dB) / $\Delta\rho \%$
        \includegraphics[width=1\textwidth]{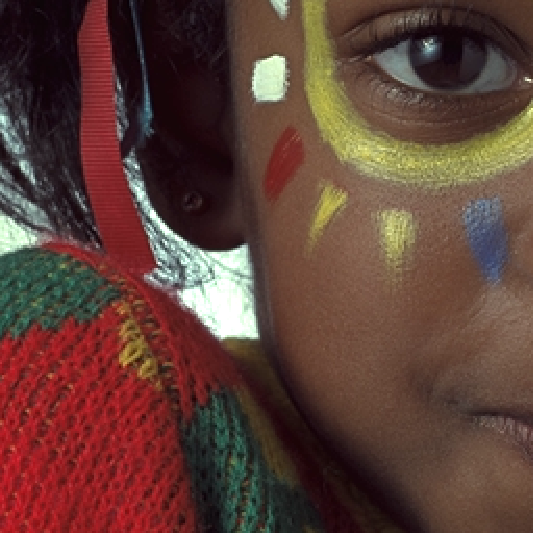}
        PSNR (dB) / $\Delta\rho \%$
    \end{minipage}
    \begin{minipage}[tbp]{0.182\linewidth}
        \centering
        \textbf{HJ-NOMA}
        \includegraphics[width=1\textwidth]{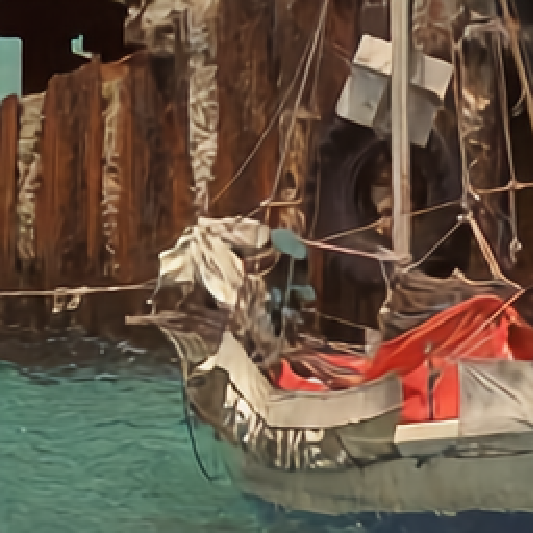}
         $\re{26.444} / +0\%$
        \includegraphics[width=1\textwidth]
        {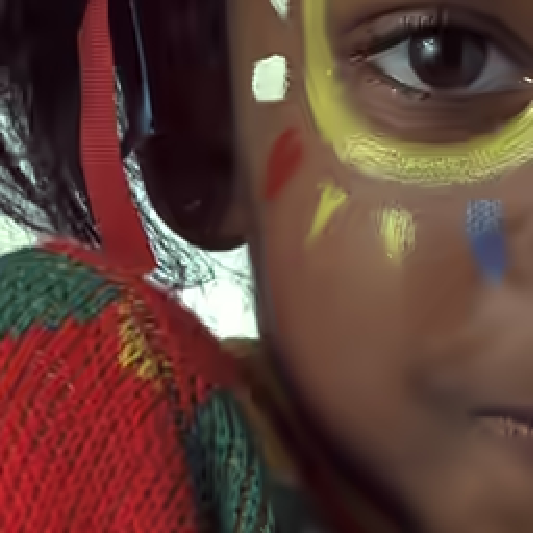}
        $\re{31.605} / -15\%$
    \end{minipage}
    \begin{minipage}[tbp]{0.182\linewidth}
        \centering
        \textbf{B-NOMA}
        \includegraphics[width=1\textwidth]{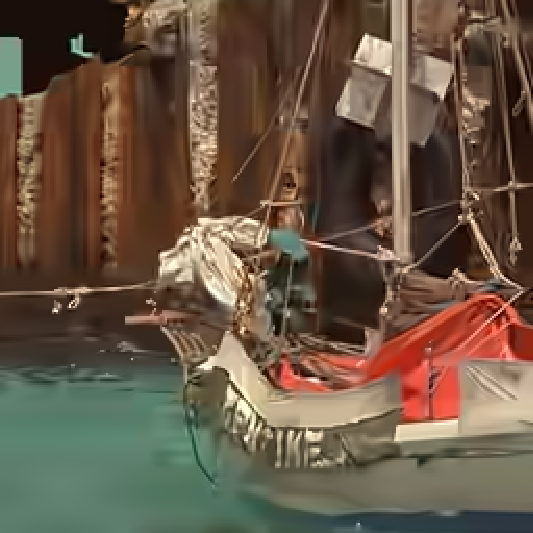}
         $26.404 / +26\%$
        \includegraphics[width=1\textwidth]{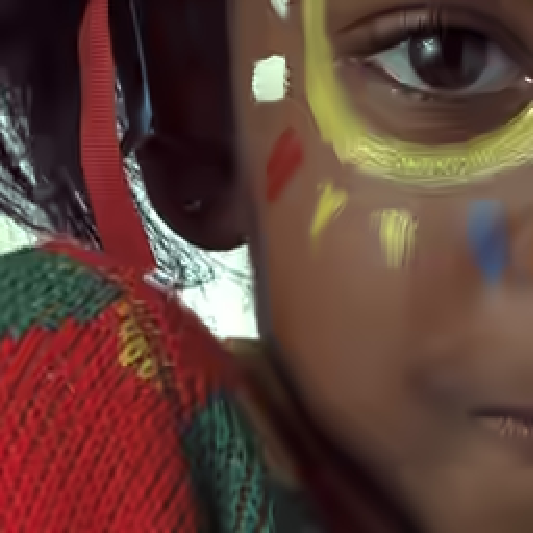}
        $31.063 / -4\%$
    \end{minipage}
    \begin{minipage}[tbp]{0.182\linewidth}
        \centering
        \textbf{S-NOMA}
        \includegraphics[width=1\textwidth]{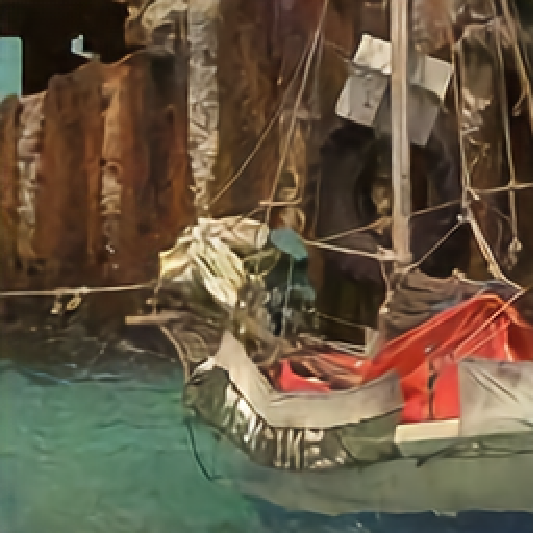}
         $25.905 / +0\%$
        \includegraphics[width=1\textwidth]{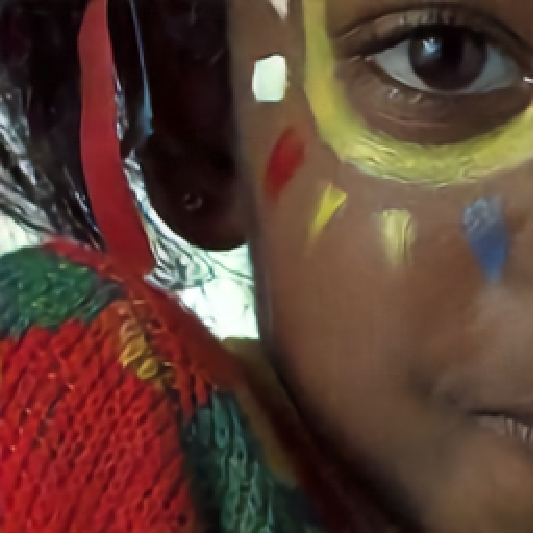}
        $29.920 / +0\%$
    \end{minipage}
    \begin{minipage}[tbp]{0.182\linewidth}
        \centering
        \textbf{B-OMA}
        \includegraphics[width=1\textwidth]{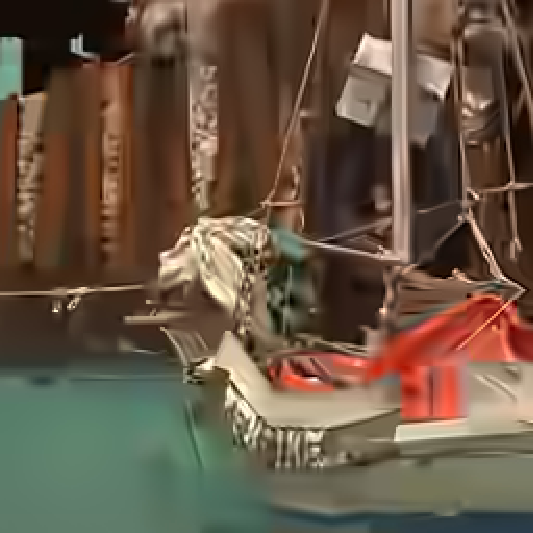}
         $24.034 / -50\%$
        \includegraphics[width=1\textwidth]{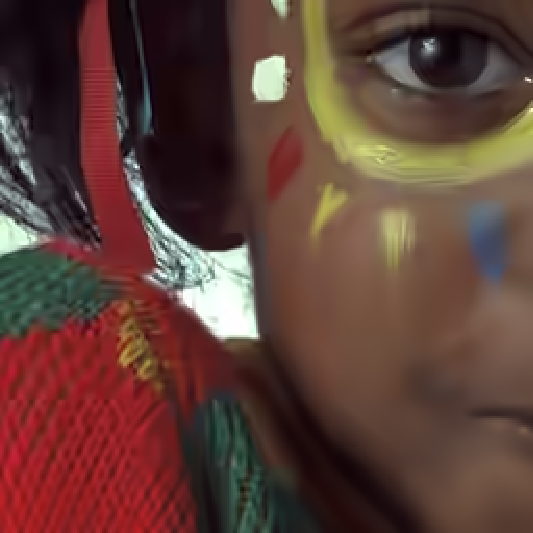}
        $30.009 / -50\%$
    \end{minipage}
    \caption{Visualization of the restored images of two users by different methods with SNR = 16 dB. $\Delta \rho\%$ denotes the extra percentage of bandwidth cost $\rho$ over that of S-NOMA ($1/16$). In HJ-NOMA, User 1 refers to SU and User 2 refers to BU.}
    \label{fig:visualization}
\end{figure*}

\begin{table}[tbp]
	\renewcommand\arraystretch{0.95}
	\begin{center}
		\caption{Comparisons in terms of the complexity of the detection module in several NOMA-based schemes. The latency is measured on a single NVIDIA RTX 4090 GPU with batch size 1.} \label{Tab2}
		\begin{tabular}{c|ccc}
			\toprule
			\multirow{2}{*}{Method} & Parameters & FLOPs & Latency \\
			& (million) & (G) & (msec / image) \\
			\midrule
			B-NOMA & / & / & 976.556 \\
            DeepSIC & 0.026 & 0.309 & 3.502 \\
            \midrule
            S-NOMA & 13.74 & 124.04 & 6.008\\
            \midrule
            \textbf{HJ-NOMA-S} & 12.87 & 18.12 & 5.383 \\
			\textbf{HJ-NOMA-F} & 198.12 & 240.53 & 18.494 \\
			\bottomrule
		\end{tabular}
	\end{center}
    \vspace{-0.15cm}
\end{table}

To better demonstrate the image transmission quality of HJ-NOMA, we visualize the images reconstructed by two users in Fig.~\ref{fig:visualization}. The bandwidth ratio of B-OMA is halved to maintain frequency orthogonality. HJ-NOMA achieves the best PSNR with the lowest overall bandwidth costs for both users. Specifically, User 1 exploits the perceptual superiority of SemCom to achieve a high visual quality in the reconstructed image, where the sharp edges and textural details are preserved. As for User 2, HJ-NOMA recovers a clear image under the limited bandwidth condition $\rho=0.053$, which is attributed to the high compression efficiency of VVC within the BU.

\subsection{Complexity and Latency Analysis}
\begin{figure}[tbp]
	\centering
\begin{minipage}[htbp]{0.48\linewidth}
	\centering
	\subfloat[]{
		\label{user1-scaling}
		\centering
		\includegraphics[width=1\textwidth]{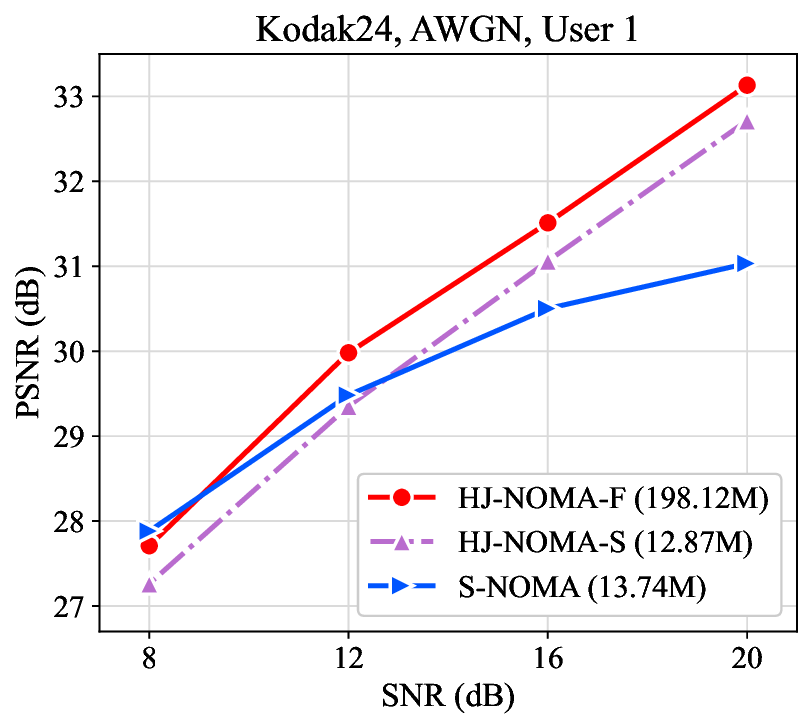}
	}
\end{minipage}
\begin{minipage}[htbp]{0.48\linewidth}
	\centering
	\subfloat[]{
		\label{user2-scaling}
		\centering
		\includegraphics[width=1\textwidth]{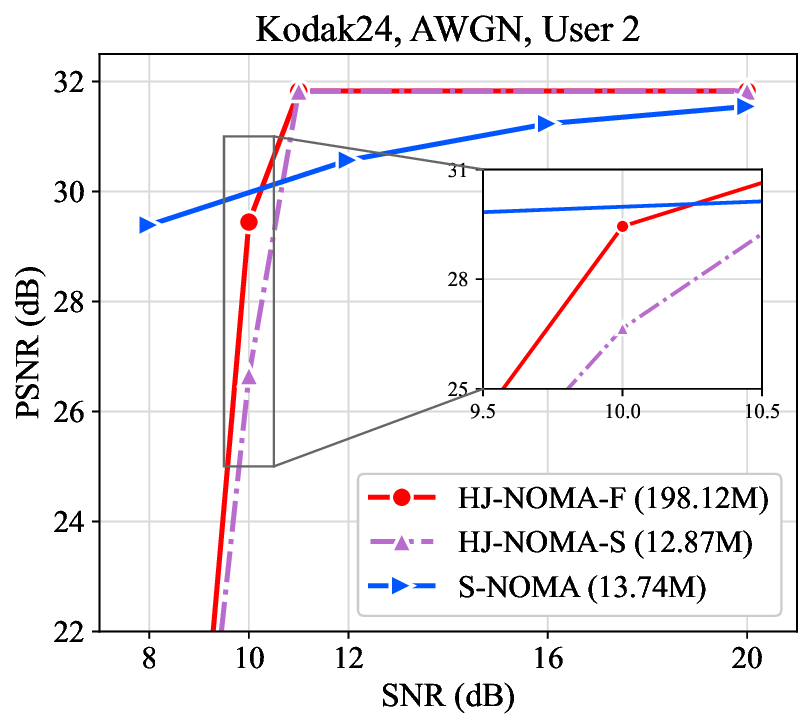}
	}
\end{minipage}	
	\caption{Reconstruction performance of HJ-NOMA with different model sizes and S-NOMA, where $\rho=1/16$. }
\label{fig:scaling}
\end{figure}

Finally, we compare the computational complexity and inference latency of each detector in the NOMA-based methods. The full configuration with $(N, H, D)=(12, 12, 576)$ is referred to as \textbf{HJ-NOMA-F}. Table~\ref{Tab2} shows that B-NOMA incurs significant latency due to its LDPC decoding and signal regeneration in conventional SIC. DeepSIC yields the lowest computational cost and latency, which is attributed to its symbol-level detection without processing the semantic features. However, it cannot directly support the heterogeneous task. Compared to S-NOMA, HJ-NOMA-F introduces a notable increase in model parameters, but the increase in FLOPs is more moderate (approximately $\times2$). Meanwhile, HJ-NOMA-F achieves a manageable latency of 18.494 ms/image, remaining substantially faster than B-NOMA.

We further introduce a lightweight variant, \textbf{HJ-NOMA-S}, which retains the architecture while scaling the ViT backbone to $(N, H, D)=(4, 6, 240)$. Compared with S-NOMA, it uses 6.3\% fewer parameters, achieves 10.4\% lower latency, and requires substantially fewer FLOPs. Fig.~\ref{fig:scaling} shows that HJ-NOMA-S outperforms S-NOMA for User 1 at moderate-to-high SNRs but becomes slightly inferior at low SNRs. For User 2, HJ-NOMA-S maintains the same saturated PSNR as HJ-NOMA-F when SNR $\ge$ 11 dB. At the BU decoding threshold (SNR = 10 dB), the PSNR degrades by 2.79 dB.

Overall, HJ-NOMA-S retains most of the performance gains of HJ-NOMA-F at moderate-to-high SNRs with substantially lower overhead. Increasing the model capacity mainly improves SU robustness and BU reliability under severe noise but inevitably leads to higher cost. Thus, HJ-NOMA-F is suitable for deployment at the BS with sufficient computing resources.

\section{Discussion}
The present system model of HJ-NOMA focuses on the fundamental two-user, single-antenna setting. In this section, we discuss its extension to larger user groups, multi-antenna transmission, and other semantic modalities.

\begin{itemize}
    \item \textbf{Larger User Groups.} 
    For multiple SUs and BUs, each user should be assigned a pre-processing filter and a post-processing head. The architecture of the ViT backbone can be retained, while its embedding dimension can be adjusted to optimize the performance. The physical consistency objective should reconstruct the superposition of all detected user signals. Since the computational complexity of the FFN layers in the ViT grows quadratically with the number of users, the current framework is primarily suitable for small NOMA groups. Large-scale access would require more computation-efficient designs, such as user grouping.

    \item \textbf{Multi-Antenna Extension.} For a multi-antenna BS, a conventional linear combiner can first transform the antenna-domain observation into user-oriented streams, which are subsequently pre-processed by the HJ-NOMA detector. Alternatively, all antenna-domain observations can be jointly fused by a learnable neural network, at the cost of increased training and inference complexity.

    \item{\textbf{Other Modalities.}} The detection principle of HJ-NOMA is not intrinsically restricted to image sources because the detector operates on semantic features and modulation symbols. For the BU, extension to another modality requires replacing the source codec, e.g., using Brotli instead of VVC for text transmission. The SU's JSCC codec also needs to be replaced and retrained. Besides, the existing detector consists of multiple image-oriented modules, such as 2D convolutions, reshaping operations, and HSAM implementation. They should be adapted to the operations tailored to the target modality.
\end{itemize}

\section{Conclusion}
In this paper, we address the critical challenges of uplink heterogeneous coexistence between SUs and BUs. By identifying the performance saturation of semantic users and robustness limitation of conventional SIC receivers, we propose HJ-NOMA, a novel framework powered by a parallel detection architecture. Through the design of the joint detection network and HSAM, we enable the simultaneous recovery of heterogeneous signals while mitigating the error propagation problem. Simulation results under both AWGN and Rayleigh MAC demonstrate that HJ-NOMA significantly outperforms baselines in terms of reconstruction fidelity and symbol detection accuracy. This work validates the potential of deep learning-aided heterogeneous NOMA for future 6G systems with diverse service integration.

\bibliographystyle{IEEEtran}
\bibliography{IEEEabrv,ref}

\end{document}